\documentclass[aps,prb,reprint,superscriptaddress,amsmath,amssymb]{revtex4-2}
\usepackage{graphicx,xcolor}
\usepackage{braket}
\newcommand{\Pmin}{+P_y^{\rm min}}
\newcommand{\Mmin}{-P_y^{\rm min}}
\newcommand{\Pmax}{+P_y^{\rm max}}
\newcommand{\Mmax}{-P_y^{\rm max}}

\begin{document}

\title{Charge-to-spin conversion and nonlinear Hall transport in graphene controlled by in-plane polarization switching of ferroelectric GeSe
}

\author{Yaroslav Zhumagulov}
\email{iaroslav.zhumagulov@epfl.ch}
\affiliation{Institute of Physics, \'Ecole Polytechnique F\'ed\'erale de Lausanne (EPFL), CH-1015 Lausanne, Switzerland}

\author{Marko Milivojevi\'c}
\email{marko.milivojevic@savba.sk}
\affiliation{Institute of Informatics, Slovak Academy of Sciences, 84507 Bratislava, Slovakia}
\affiliation{Faculty of Physics, University of Belgrade, 11001 Belgrade, Serbia}

\date{\today}

\begin{abstract}
In-plane ferroelectricity offers a way to selectively control spin accumulation and nonlinear charge transport in graphene.
Using first-principles downfolding and symmetry analysis, we investigate how switching the in-plane ferroelectric polarization of monolayer GeSe affects graphene.
We predict that reversing the ferroelectric polarization simultaneously reverses the current-induced out-of-plane spin accumulation and the nonlinear Hall current in graphene.
In contrast, the conventional spin Hall conductivity remains unchanged, which provides a means of distinguishing the Edelstein and spin Hall contributions to out-of-plane spin signals.
The longest-lived spins in graphene lie nearly along the polarization axis.
Our microscopic analysis of proximity-induced spin-orbit interactions explains how ferroelectric switching reverses the out-of-plane spin accumulation while preserving the spin lifetime anisotropy.
Our results suggest that combined measurements of spin accumulation and Hall transport could enable electrical readout of the ferroelectric state and distinguish polarization switching from interlayer sliding.
\end{abstract}

\maketitle

\section{Introduction}

Graphene has a weak intrinsic spin-orbit coupling~\cite{Gmitra2009}, yet proximity to a van der Waals material can strongly enhance it while preserving the Dirac spectrum~\cite{Avsar2014,Gmitra2015,Gmitra2016,Sierra2021,ZF25}.
The symmetry of the interface determines how the enhanced coupling affects spin relaxation and charge-to-spin conversion.
In graphene on hexagonal transition-metal dichalcogenides, the valley-Zeeman interaction favors out-of-plane spin polarization and can lead to much longer lifetimes for out-of-plane spins than for in-plane spins~\cite{Kochan2017,Gmitra2016,Cummings2017,GIK+17}.
A tangential Rashba spin texture, in turn, gives rise to the conventional Rashba-Edelstein effect, in which a charge current generates an in-plane spin density perpendicular to the current~\cite{E90,OMR+17,Ghiasi2019,BST+20}.
Twisting the layers can introduce a radial component of the Rashba field~\cite{Frank2024,Lee2022b,Naimer2021} and induce a spin density parallel to the current~\cite{Veneri2022,Lee2022b,Tenzin2023,Sousa2020}.
Experiments have also revealed unconventional charge-to-spin conversion in graphene on metallic and semimetallic dichalcogenides~\cite{HKZ+21,OSH+23,ZHK20,CSC+22,IGH+22,Chi2024}.
Of particular interest is the generation of an out-of-plane spin density by an in-plane current, because out-of-plane spins can exert an antidamping torque on an adjacent magnet~\cite{Sousa2020}.

The spin texture also determines how rapidly the induced spins relax.
A spin-orbit field that points along a common axis for all momenta protects spins aligned with that axis against Dyakonov-Perel relaxation~\cite{Bernevig2006,Schliemann2017}.
Such a persistent spin texture can arise from a balance between Rashba and Dresselhaus couplings in semiconductor quantum wells or from crystal symmetry~\cite{Tao2018,Kilic2025}.
In graphene on PdSe$_2$, a persistent in-plane component of the spin texture makes the spin lifetime depend strongly on the in-plane spin orientation~\cite{SST+25}.
In monolayer WTe$_2$, the persistent spin texture cants away from the layer normal~\cite{Garcia2020}.
Przybysz \textit{et al.}~\cite{Przybysz2026} attributed the survival of the texture near the $Q$ point of the Brillouin zone in graphene-covered WTe$_2$ to approximate mirror symmetry.

Symmetry constrains both the generation of out-of-plane spins and the nonlinear response of the charge current.
A threefold rotation about the layer normal forbids both a linear out-of-plane Edelstein response and an in-plane Berry curvature dipole.
In a time-reversal-symmetric system with broken inversion symmetry, a finite Berry curvature dipole can generate a transverse charge current quadratic in the applied electric field, the nonlinear Hall effect~\cite{Sodemann2015}.
Experiments have observed the effect in few-layer WTe$_2$~\cite{Ma2019,Kang2019}, and theory predicts it in strained graphene~\cite{Battilomo2019}.
Ferroelectric switching offers a way to reverse selected transport responses electrically.
For example, reversing the out-of-plane polarization of In$_2$Se$_3$ reverses the direction of a spin current in proximitized graphene~\cite{MMJ+26}.
In WTe$_2$ multilayers with an odd number of layers, calculations predict that the ferroelectric transition reverses the nonlinear Hall current~\cite{WangQian2019}, and experiments found that electrically driven interlayer sliding reverses the Berry curvature dipole~\cite{Xiao2020}.

Group-IV monochalcogenide monolayers, such as GeSe and SnTe, combine intrinsic persistent spin textures~\cite{Absor2019} with in-plane ferroelectricity~\cite{Gomes2015,Fei2016,Hanakata2016,Wan2017,Chang2016}.
Their $C_{2v}$ symmetry allows a spin-orbit term proportional to $k_xs_z$, where $k_x$ is the momentum perpendicular to the polarization $\mathbf{P}$ and $s_z$ is the out-of-plane spin component.
The coefficient of the term reverses sign with $\mathbf{P}$.
First-principles calculations for twisted graphene/SnTe revealed a ferroelectric Rashba field and anisotropic in-plane spin relaxation in graphene~\cite{MGK+24}.
In trilayer graphene on SnS, experiments found a gate-tunable spin Hall effect up to room temperature~\cite{Yang2024}.
GeSe, the monochalcogenide in our work, has a higher calculated polarization switching barrier than SnTe~\cite{WQ17,Absor2019}.
We align the two layers so that the rectangular GeSe lattice breaks graphene's threefold rotational symmetry while preserving a mirror plane containing $\mathbf{P}$.
The remaining mirror symmetry allows both the out-of-plane spin accumulation and the nonlinear Hall current for an electric field perpendicular to $\mathbf{P}$ and forbids them for an electric field parallel to it.

\begin{figure*}[t]
\centering
\includegraphics[width=\textwidth]{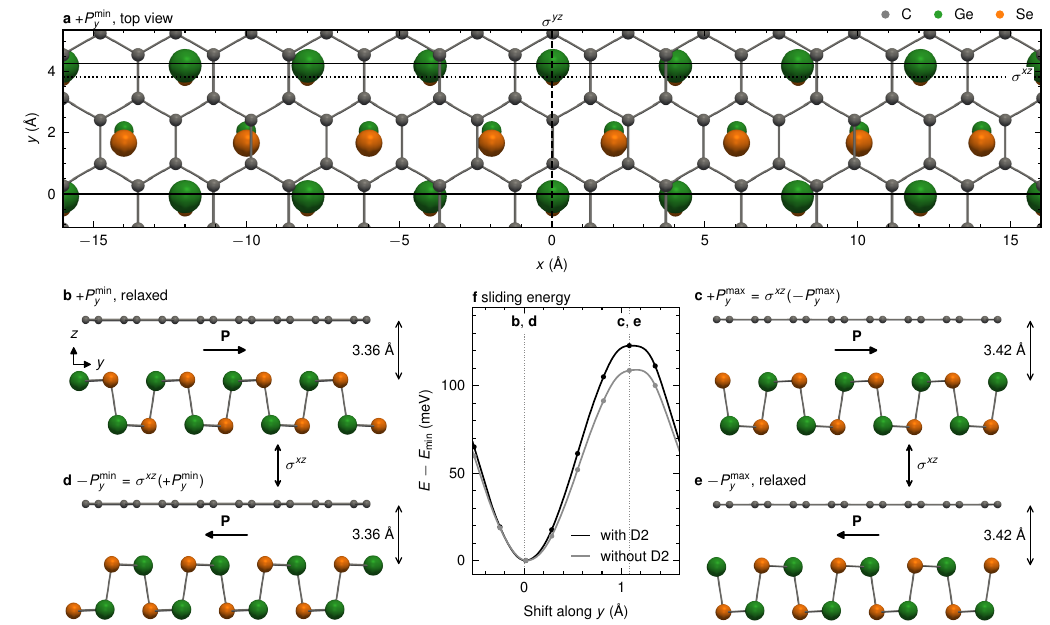}
\caption{Graphene on monolayer GeSe.
(a) Top view of the relaxed structure $\Pmin$ over the $13\times\sqrt{3}$ graphene/$8\times1$ GeSe supercell of size $L_x\times L_y$, outlined in black.
Large Ge and Se spheres belong to the GeSe sublayer next to graphene, small ones to the far sublayer.
The dashed line marks the mirror plane $\sigma^{yz}$, which contains the polarization $\mathbf{P}$ and a C--C bond parallel to $y$; the dotted line marks the mirror plane $\sigma^{xz}$ through the centers of the C--C bonds parallel to $y$.
(b)--(e) Side views along $x$ of the relaxed structures, (b) $\Pmin$ and (e) $\Mmax$, and of their mirror images, (d) $\Mmin=\sigma^{xz}(\Pmin)$ and (c) $\Pmax=\sigma^{xz}(\Mmax)$, which reverse the polarization at the registry of their parents.
Each row shares the direction of $\mathbf{P}$, each column the registry.
Black arrows show the direction of $\mathbf{P}$, which follows from the displacement of Ge relative to Se along $y$; the marks on the right show the distance between the graphene plane and the mean plane of the adjacent GeSe sublayer.
(f) Sliding energy of graphene along $y$ over one period, measured from its minimum, from rigid shifts of graphene in $\Mmax$ without spin-orbit coupling, with and without the D2 van der Waals correction.
Symbols show the computed energies and lines a Fourier series fitted to the energies and the computed forces on graphene.
Dotted lines mark the registries of the left column (b) and (d) at the minimum and of the right column (c) and (e) at the maximum.}
\label{fig:structure}
\end{figure*}

Can reversing the \emph{in-plane} polarization switch both the out-of-plane spin accumulation and the nonlinear Hall current in graphene while the applied electric field remains fixed?
Whereas Ref.~\cite{Jafari2022} predicts ferroelectric control of charge-to-spin conversion in WTe$_2$ itself, we focus on the response that a ferroelectric substrate induces in graphene.
We use first-principles downfolding~\cite{ZFT+26} to resolve the proximity-induced interactions in a fixed Wannier basis of isolated graphene.
When we relax the two polarization orientations independently, we obtain structures with different interlayer registries.
To separate the effects of polarization reversal and interlayer sliding, we consider both polarization orientations at each of the two registries shown in Fig.~\ref{fig:structure}.
We denote the four structures by $\pm P_y^{\rm min}$ and $\pm P_y^{\rm max}$, where the sign gives the direction of $\mathbf{P}$ along the $y$ axis and the superscript the registry, at the minimum or the maximum of the sliding energy.

We find that the longest-lived spins in graphene lie nearly along the in-plane polarization axis.
We trace the leading contribution to the out-of-plane Edelstein response to a component of the Rashba field perpendicular to the same axis.
For a fixed electric field perpendicular to $\mathbf{P}$, switching between the two mirror-related energy minima, $\Pmin$ and $\Mmin$, reverses both the out-of-plane spin accumulation and the nonlinear Hall current, while leaving the conventional spin Hall conductivity unchanged.
The sign changes follow exactly from the mirror symmetry; our calculations supply the magnitudes and identify the proximity-induced couplings that set them.
In contrast to graphene/In\(_2\)Se\(_3\)~\cite{MMJ+26}, where ferroelectric switching reverses the chirality of the in-plane spin texture, polarization reversal in graphene/GeSe preserves the in-plane components of the Rashba field while reversing its out-of-plane component.
Changing the interlayer registry at fixed polarization has a distinct signature near the Dirac point.
The nonlinear Hall response and the conventional spin Hall conductivity change sign between the two registries, whereas the out-of-plane spin accumulation generally retains its sign.
Comparing the spin accumulation and Hall signals could therefore distinguish polarization reversal from interlayer sliding in transport measurements.

\section{Model and computational details}
\label{sec:model}
Monolayer GeSe has the black-phosphorus-type structure with space group $Pmn2_1$ and point group $C_{2v}$~\cite{Gomes2015,Absor2019}.
Its lattice parameters are $a=3.99$~\AA\ along the zigzag direction and $4.26$~\AA\ along the armchair direction, which carries the polarization~\cite{Absor2019}.
We align the zigzag directions of GeSe and graphene with the $x$ axis and their armchair directions with the $y$ axis, so $\mathbf{P}$ lies along $y$; the $z$ axis is the layer normal.
A rectangular graphene supercell with 52 carbon atoms, $L_x=13a_0$ and $L_y=\sqrt{3}a_0$, with graphene lattice constant $a_0=2.46$~\AA, matches an $8\times1$ GeSe supercell of 16 Ge and 16 Se atoms (Fig.~\ref{fig:structure}).
To keep graphene undeformed, we slightly strain GeSe, preserving its $C_{2v}$ symmetry.
The GeSe substrate reduces the point group of graphene from $D_{6h}$ to $C_{1v}$.
The remaining symmetry operation is the reflection across the vertical mirror plane $\sigma^{yz}$, which contains $\mathbf{P}$ and the layer normal and passes through a C--C bond parallel to the $y$ axis.
The reflection maps each graphene sublattice onto itself and forbids a polarization component along the $x$ axis.

We perform density functional theory calculations with \textsc{Quantum ESPRESSO}~\cite{QE1,QE2} using the Perdew-Burke-Ernzerhof functional~\cite{PBE} and optimized norm-conserving Vanderbilt pseudopotentials~\cite{H13} from the PseudoDojo table (version 0.4, standard accuracy)~\cite{PseudoDojo}.
The kinetic-energy cutoffs are 70~Ry for the wave functions and 280~Ry for the charge density.
The Grimme D2 correction describes van der Waals interactions~\cite{G06,BCF+08}.
We first relax the atomic positions without spin-orbit coupling, with scalar-relativistic pseudopotentials, on a $6\times45\times1$ Monkhorst-Pack mesh, until the residual forces drop below $10^{-4}$~Ry/bohr.
Graphene stays flat to within 0.06~\AA.
For the relaxed structures, we then include spin-orbit coupling through noncollinear spinor wave functions and fully relativistic pseudopotentials of the same table.
For downfolding, the self-consistent calculations sample the supercell Brillouin zone on a $3\times21$ mesh that contains both Dirac points.
We use Marzari-Vanderbilt smearing~\cite{Marzari1999} of 1~mRy and converge the self-consistent cycle to $10^{-8}$~Ry.
A vacuum of 24~\AA\ separates periodic images along $z$, and a dipole correction~\cite{B99} removes the artificial field across the asymmetric slab.
No GeSe band crosses the Fermi level $E_F$: the Dirac point lies 0.11~eV above the valence-band maximum of GeSe.

The reflection $\sigma^{xz}$ across the plane through the centers of the C--C bonds parallel to $y$ reverses $\mathbf{P}$.
It maps graphene onto itself and exchanges its sublattices.
Switching $\mathbf{P}$ in the heterostructure yields its $\sigma^{xz}$ image only up to structural relaxation and interlayer registry.
We therefore relax the $\Pmin$ and $\Mmax$ structures independently.
Relative to the mirror image of $\Pmin$, graphene in $\Mmax$ sits about 1~\AA\ farther along $y$ and slightly farther from GeSe.
To separate the polarization from the registry, we also use the $\sigma^{xz}$ images of the two relaxed structures, $\Mmin=\sigma^{xz}(\Pmin)$ and $\Pmax=\sigma^{xz}(\Mmax)$ [Fig.~\ref{fig:structure}(b)--(e)].

To compare the energies of the registries, we calculate the sliding energy of graphene relative to GeSe along the polarization axis.
The registry repeats after a displacement of $L_y/2\approx 2.13$~\AA{} along $y$: up to a lattice vector of graphene, the displacement equals a shift of graphene by $a_0/2$ along $x$, which leaves the registry unchanged because the strained GeSe satisfies $13a_0=8a$.
Starting from the relaxed $\Mmax$ structure, we rigidly displace graphene along $y$ over one period and calculate the total energy without spin-orbit coupling.
The sliding energy depends almost sinusoidally on the displacement, with a single minimum and a single maximum per period [Fig.~\ref{fig:structure}(f)].
The relaxed $\Mmax$ structure lies at the maximum, where the net force on graphene along $y$ vanishes as it does at the minimum, so the relaxation can end at either extremum.
The minimum occurs at the registry of $\Mmin$ and lies approximately 120~meV per supercell below the maximum.
Neglecting the D2 correction does not qualitatively alter the profile.

By mirror symmetry, $\Pmin$ and $\Pmax$ lie at the minimum and the maximum for the opposite polarization, respectively.
Provided that graphene is free to slide relative to GeSe, we therefore expect ferroelectric switching to connect the two equivalent minima $\Pmin$ and $\Mmin$.
Although metallic graphene screens lateral electric fields, voltage pulses that a scanning tunneling microscope tip applies to graphene next to a SnSe monolayer reverse the in-plane polarization of the monolayer at room temperature~\cite{Chang2020}.
The two relaxed structures $\Pmin$ and $\Mmax$ are not the switching pair, because they differ in both polarization and registry.
If the centers of the two layers kept their relative position while $\mathbf{P}$ reverses, graphene would end up 0.3 to 0.4~\AA\ from the new minimum, depending on whether the geometric center or the center of mass of GeSe stays fixed.
At such a displacement, the energy is only 25 to 40~meV per supercell above the minimum, with no barrier in between.
By polarization reversal at fixed registry, we mean the switching between two mirror images, which both lie either at the minimum or at the maximum of the sliding energy.
The pair $\Pmax$ and $\Mmax$, at the least favorable registry, tests how strongly our results depend on the registry.

We obtain the proximity coupling with the downfolding procedure of Ref.~\cite{ZFT+26}.
We compute the Kohn-Sham Hamiltonian $H_0$ of isolated graphene in its primitive cell, without spin-orbit coupling and with the supercell lattice constant, and the Hamiltonian $H$ of the heterostructure with the same cutoffs and pseudopotentials.
The perturbation $V=H-H_0$ contains differences in the local Kohn-Sham potential and the nonlocal pseudopotential operators, including their spin-orbit parts; since $H_0$ has no spin-orbit coupling, $V$ also includes graphene's intrinsic coupling.
The $p_z$ maximally localized Wannier functions of isolated graphene, one on each sublattice for each spin and computed on a $12\times12$ mesh~\cite{Marzari2012,Souza2001,Pizzi2020}, span the target subspace, with projector $\mathcal{P}$ and complement $\mathcal{Q}=1-\mathcal{P}$.
L\"owdin partitioning~\cite{Lowdin1951} then gives the proximity operator at energy $E$,
\begin{equation}
\mathcal{V}(E)=\mathcal{P}V\mathcal{P}+\mathcal{P}V\mathcal{Q}\,\frac{1}{E-\mathcal{Q}H\mathcal{Q}}\,\mathcal{Q}V\mathcal{P} ,
\label{eq:Vdown}
\end{equation}
where the first term is the direct projection and the second term describes hybridization with GeSe states.
We evaluate $\mathcal{V}$ at $E_F$ on a $3\times14$ mesh of supercell momenta and use its linear form $\mathcal{V}(E)=\mathcal{V}(E_F)+(E-E_F)\,\partial\mathcal{V}/\partial E$, with the derivative from the two lowest fermionic Matsubara frequencies at 10~K.
The linear form holds within 0.1~eV of $E_F$, the range of all computed responses.
We interpolate $\mathcal{V}$ between the mesh points in Fourier space.

The supercell couples graphene momenta that differ by a reciprocal vector $\mathbf{G}=(2\pi m_x/L_x,\,2\pi m_y/L_y)$, where $m_x$ and $m_y$ are integers.
Matrix elements of $\mathcal{V}$ diagonal in the momentum $\mathbf{k}$ give the uniform couplings, and those between $\mathbf{k}$ and $\mathbf{k}+\mathbf{G}$ give their spatial modulation within the supercell.

We compute the responses with \textsc{WannierBerri}~\cite{Tsirkin2021} from the linearized model, which we interpolate onto a $6\times42$ supercell mesh.
Its eigenvalue problem has the overlap $1-\partial\mathcal{V}/\partial E$, which we remove by symmetric orthogonalization.
The Brillouin-zone integrals use a $480\times3600$ $k$ mesh with 14 steps of adaptive refinement.
The current-induced spin density follows from Boltzmann theory with a constant momentum relaxation time $\tau_p$, and the spin conductivity from the intrinsic Kubo formula.
All responses use Fermi-Dirac occupations at 10 or 30~K and the spin operator of the graphene $p_z$ functions.
We symmetrize the integration with $\sigma^{yz}$ and time reversal, so the components that $\sigma^{yz}$ forbids vanish identically.

\section{Symmetry and effective Hamiltonian}
\label{sec:sym}

We write the uniform low-energy Hamiltonian of each valley in the basis $\{\ket{A\!\uparrow},\ket{B\!\uparrow},\ket{A\!\downarrow},\ket{B\!\downarrow}\}$ of the sublattices $A$ and $B$ and the two spin directions as $H_{\rm orb}+H_{\rm SOC}$.
The orbital part is
\begin{equation}
H_{\rm orb}=\hbar(\tau v_x\sigma_x k_x+v_y\sigma_y k_y)+\Delta\sigma_z+\Delta_x\sigma_x ,
\label{eq:Horb}
\end{equation}
where $\hbar$ is the reduced Planck constant, $\tau=\pm1$ labels the valleys at the corners $K$ and $K'$ of the graphene Brillouin zone, and we measure $\mathbf{k}$ from the respective corner.
The Pauli matrices $\sigma_i$ and $s_i$, $i=x,y,z$, act on sublattice and spin, and $\sigma_0$ and $s_0$ are unit matrices~\cite{Kochan2017,Gmitra2016}.
The staggered sublattice potential is $\Delta$.
Broken threefold symmetry allows different Dirac velocities $v_x$ and $v_y$ along $x$ and $y$ and the $\Delta_x$ term~\cite{MGK+24}, which shifts the cones along $k_x$ by $-\tau\Delta_x/(\hbar v_x)$.
We choose sublattice $A$ as the carbon atoms whose bond parallel to $y$ points along $+y$; valley $K$, with $\tau=+1$, then folds onto $k_x=-2\pi/(3L_x)$ of the supercell and $K'$ onto $k_x=+2\pi/(3L_x)$.
The two momenta differ by $4\pi/(3L_x)$, which is not a reciprocal vector of the supercell, so no $\mathbf{G}$ couples them and $\mathcal{V}$ is valley diagonal.

Time reversal maps $\tau\to-\tau$, $\mathbf{k}\to-\mathbf{k}$, $\mathbf{s}\to-\mathbf{s}$, and $\sigma_y\to-\sigma_y$.
The mirror $\sigma^{yz}$ maps $\tau\to-\tau$, $k_x\to-k_x$, and $(s_x,s_y,s_z)\to(s_x,-s_y,-s_z)$, and leaves $\sigma_i$ unchanged.
The momentum-independent spin-orbit terms that survive both operations are
\begin{align}
H_{\rm SOC}={}&\lambda_{\rm KM}\,\tau\sigma_zs_z+\lambda_{\rm VZ}\,\tau s_z+\lambda^{z}_{x}\,\tau\sigma_xs_z\nonumber\\
&+\lambda^{y}_{\rm VZ}\,\tau s_y+\lambda^{y}_{z}\,\tau\sigma_zs_y\nonumber\\
&+\lambda_{R1}\,\tau\sigma_xs_y-\lambda_{R2}\,\sigma_ys_x .
\label{eq:Hsoc}
\end{align}

\begin{table*}[t]
\caption{\label{tab:hamiltonian}
Parameters of the effective Hamiltonian, Eqs.~(\ref{eq:Horb}), (\ref{eq:Hsoc}), and (\ref{eq:tilt}), at the cone center $\mathbf{k}_c$ of the four graphene/GeSe structures, and the parity of the corresponding operators under $\sigma^{xz}$.
First-principles calculations give the parameters of $\Pmin$ and $\Mmax$; the parities give those of the mirror images $\Mmin$ and $\Pmax$.
All energies are in meV, the tilts in meV\,\AA, and $\hbar v_x$ and $\hbar v_y$ in eV\,\AA.
For comparison, pristine graphene with Dirac velocity $v_0$ has $\hbar v_0=5.510$~eV\,\AA.}

\begin{ruledtabular}
\begin{tabular}{llcrrrr}
& & & \multicolumn{2}{c}{Energy minimum}
    & \multicolumn{2}{c}{Energy maximum} \\
\cline{4-5}\cline{6-7}
Parameter & Operator & $\sigma^{xz}$
& $\Pmin$ & $\Mmin$ & $\Pmax$ & $\Mmax$ \\
\hline
$\hbar v_x$ & $\tau\sigma_x k_x$ & even
& 5.299 & 5.299 & 5.202 & 5.202 \\
$\hbar v_y$ & $\sigma_y k_y$ & even
& 5.260 & 5.260 & 5.229 & 5.229 \\
$\Delta$ & $\sigma_z$ & odd
& $-1.79$ & $+1.79$ & $+1.21$ & $-1.21$ \\
$\Delta_x$ & $\sigma_x$ & even
& $+17.4$ & $+17.4$ & $-5.5$ & $-5.5$ \\
\hline
$\lambda_{\rm KM}$ & $\tau\sigma_zs_z$ & even
& $-0.66$ & $-0.66$ & $+0.55$ & $+0.55$ \\
$\lambda_{\rm VZ}$ & $\tau s_z$ & odd
& $-0.22$ & $+0.22$ & $-0.15$ & $+0.15$ \\
$\lambda^z_x$ & $\tau\sigma_xs_z$ & odd
& $+0.38$ & $-0.38$ & $+0.14$ & $-0.14$ \\
$\lambda^y_{\rm VZ}$ & $\tau s_y$ & even
& $+0.96$ & $+0.96$ & $+1.24$ & $+1.24$ \\
$\lambda^y_z$ & $\tau\sigma_zs_y$ & odd
& $-0.38$ & $+0.38$ & $+0.30$ & $-0.30$ \\
$\lambda_{R1}$ & $\tau\sigma_xs_y$ & even
& $+1.10$ & $+1.10$ & $+0.39$ & $+0.39$ \\
$\lambda_{R2}$ & $-\sigma_ys_x$ & even
& $-0.10$ & $-0.10$ & $-0.13$ & $-0.13$ \\
\hline
$t$ & $\tau q_x\sigma_0$ & even
& $-106$ & $-106$ & $+61$ & $+61$ \\
$\beta_y$ & $q_xs_y$ & even
& $-11.6$ & $-11.6$ & $-8.9$ & $-8.9$ \\
$\beta_z$ & $q_xs_z$ & odd
& $-2.6$ & $+2.6$ & $-12.9$ & $+12.9$ \\
\end{tabular}
\end{ruledtabular}
\end{table*}

The Kane-Mele and valley-Zeeman couplings $\lambda_{\rm KM}$ and $\lambda_{\rm VZ}$ and the Rashba couplings $\lambda_{R1}$ and $\lambda_{R2}$ are familiar from graphene on dichalcogenides, where the $C_{3v}$ symmetry of the heterostructure requires $\lambda_{R1}=\lambda_{R2}$ and removes all other spin-orbit terms~\cite{Kochan2017,Gmitra2016}.
The Rashba coupling $\lambda_{R1}$ couples $s_y$ to motion along $x$, and $\lambda_{R2}$ couples $s_x$ to motion along $y$.
Among the other terms, the in-plane valley-Zeeman coupling $\lambda^y_{\rm VZ}$ acts on the spin along the polarization axis, and $\lambda^y_z$ is its counterpart with the sublattice structure of the Kane-Mele term.
The term with $\lambda^z_x$ couples $s_z$ to motion along $x$.
The mirror forbids, in particular, $\tau s_x$ and the radial Rashba term $\tau\sigma_xs_x+\sigma_ys_y$.

Time reversal and the mirror also allow terms linear in $\mathbf{k}$.
Three of them act equally on the two sublattices and tilt the cones,
\begin{equation}
H_{\rm tilt}=t\,\tau q_x\sigma_0+q_x(\beta_ys_y+\beta_zs_z) ,
\label{eq:tilt}
\end{equation}
where $\mathbf{q}=\mathbf{k}-\mathbf{k}_c$ is the momentum measured from the cone center $\mathbf{k}_c$, our expansion point close to the Dirac point, at $(k_x,k_y)=(-3.11\,\tau,0)\times10^{-3}$~\AA$^{-1}$ for $\Pmin$ and $(1.10\,\tau,0)\times10^{-3}$~\AA$^{-1}$ for $\Mmax$, and at the same points for their images.
The tilt $t$ is the same for both spins, whereas $\beta_y$ and $\beta_z$ tilt the cones of opposite $s_y$ and $s_z$, respectively, in opposite directions.
The three tilts and the eleven further linear terms that the Supplemental Material~\cite{SM} lists vanish at $\mathbf{k}_c$; the spin-dependent ones reach at most $0.05$~meV at an energy of $20$~meV from the Dirac point.
The computed responses of Sec.~\ref{sec:responses} contain all of them.

We obtain the parameters of Table~\ref{tab:hamiltonian} by projecting the downfolded Hamiltonian onto the terms of Eqs.~(\ref{eq:Horb}) and (\ref{eq:Hsoc}) at $\mathbf{k}_c$.
The cone shift $\Delta_x$ is the coefficient of $\sigma_x$ at $\mathbf{k}_c$ minus the contribution $\hbar\tau v_xk_{c,x}$ of the velocity term.
The coefficients of all linear terms, including the velocities and the tilts, are projections of the momentum derivative of the downfolded Hamiltonian at the same point.
The cone center lies on the line $k_y=0$, within $10^{-4}$~\AA$^{-1}$ of the Dirac-point momentum $\mathbf{k}_D$, which minimizes the direct energy gap between the two middle bands.
We define the corresponding Dirac-point energy as $E_D=\frac{1}{4}\sum_{j=1}^{4}E_j(\mathbf{k}_D)$, where $E_1,\dots,E_4$ are the energies of the four Dirac bands in ascending order.

The mirror $\sigma^{xz}$, which relates each structure to its polarization-reversed image, keeps $\tau$ and $k_x$ and reverses $k_y$, $s_x$, $s_z$, $\sigma_y$, and $\sigma_z$.
In the images, the couplings of the operators that Table~\ref{tab:hamiltonian} marks as odd therefore change sign, whereas the even ones keep the values of the parent structure.

The proximity-induced spin-orbit couplings reach the meV scale, comparable to those reported for graphene on WSe$_2$~\cite{Gmitra2016}.
The in-plane valley-Zeeman coupling $\lambda^y_{\rm VZ}$ and the Rashba coupling $\lambda_{R1}$ dominate, and both act on the spin component along the polarization axis.
The two Rashba couplings have opposite signs and differ substantially in magnitude, with $|\lambda_{R1}/\lambda_{R2}|\approx 11$ for $\Pmin$ and $3$ for $\Mmax$.

Comparing the two independently relaxed structures $\Pmin$ and $\Mmax$, we find that only the spin-orbit couplings to the out-of-plane spin component $s_z$ change sign.
The couplings to the in-plane spin components retain their signs, although their magnitudes depend on the registry.
To isolate the effect of interlayer sliding, we compare $\Mmin$ and $\Mmax$, which share the polarization direction but differ in registry.
Changing the registry reverses the sign of the staggered sublattice potential $\Delta$ and of the two spin-orbit couplings with the same sublattice dependence $\sigma_z$, namely $\lambda_{\rm KM}$ and $\lambda^y_z$.
The cone shift $\Delta_x$ and the tilt $t$ also change sign, whereas all remaining couplings preserve their signs.

\subsection{Local and effective proximity-induced interactions}
\label{sec:local}

The lattice mismatch between graphene and GeSe makes the local environment of the carbon atoms vary across the supercell, so the proximity-induced interactions depend on position.
To resolve them in real space~\cite{ZFT+26}, we expand the matrix elements of $\mathcal{V}(E_F)$ between the momenta $\mathbf{K}-\mathbf{G}/2$ and $\mathbf{K}+\mathbf{G}/2$ around the Dirac momentum $\mathbf{K}$ of each valley in the sixteen independent matrices $\sigma_i s_j$, with $i,j=0,x,y,z$.
Each matrix defines a channel $c$ with the expansion coefficients $\lambda_{c,\mathbf{G}}$ and the local field $\lambda_c(\mathbf{r})=\sum_{\mathbf{G}}\lambda_{c,\mathbf{G}}\,e^{-i\mathbf{G}\cdot\mathbf{r}}$ at the in-plane position $\mathbf{r}$, where $\mathbf{G}$ runs over the first Brillouin zone of graphene.
The field $\lambda_c(\mathbf{r})$ is the Wigner transform of a nonlocal operator at the Dirac momentum, not a parameter of the atoms at $\mathbf{r}$.

Of the sixteen fields, ten are even under the mirror $\sigma^{yz}$, including the seven spin-orbit terms entering Eq.~(\ref{eq:Hsoc}).
The remaining six are odd and vanish upon averaging over the supercell.

To first order in $\mathcal{V}$, the supercell averages of the fields determine the uniform terms of the effective Hamiltonian.
Higher-order contributions from the spatial modulation, together with the energy dependence of $\mathcal{V}$, renormalize them.
Consequently, the effective spin-orbit couplings in Table~\ref{tab:hamiltonian} differ from the averages, which the Supplemental Material~\cite{SM} lists together with maps of the other local fields, by up to 25\%, except for the small couplings $\lambda_{\rm VZ}$ and $\lambda^z_x$ of $\Mmax$, which exceed their averages by more than 30\%.

\begin{figure*}[t]
\centering
\includegraphics[width=\textwidth]{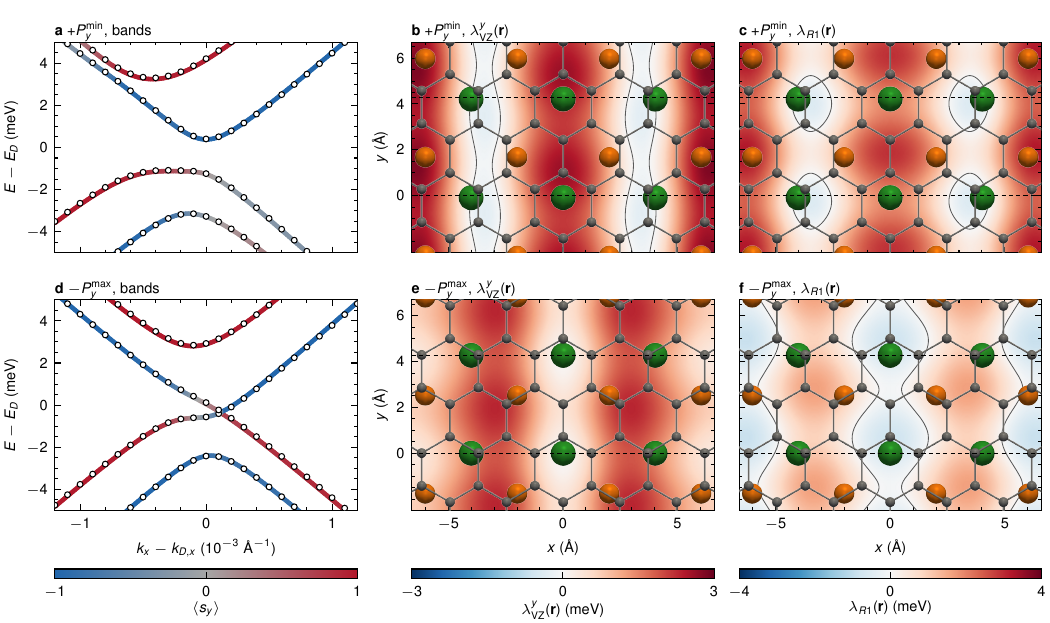}
\caption{Bands and dominant local spin-orbit fields of graphene/GeSe for $\Pmin$ (top row) and $\Mmax$ (bottom row).
(a), (d) Bands of the $K$ valley near the Dirac point along $k_x$, measured from the Dirac-point momentum $\mathbf{k}_D$ and energy $E_D$.
Circles and lines denote the first-principles bands and the downfolded bands folded onto the supercell Brillouin zone, respectively.
The color scale represents the spin expectation value $\langle s_y\rangle$ along the polarization axis.
We shift the downfolded bands rigidly by $+0.55$~meV in energy and by $-5\times10^{-5}$~\AA$^{-1}$ along $k_x$ for $\Pmin$, and by $+0.36$~meV and $+3\times10^{-5}$~\AA$^{-1}$ for $\Mmax$.
(b), (e) In-plane valley-Zeeman field $\lambda^y_{\rm VZ}(\mathbf{r})$ and (c), (f) Rashba field $\lambda_{R1}(\mathbf{r})$ for the $K$ valley at the Fermi level, in the coordinates of Fig.~\ref{fig:structure}, over about two periods $L_x/5$ of the local alignment around the mirror plane $x=0$.
Thin gray lines mark the zeros of the fields.
The horizontal dashed lines mark the supercell boundaries along $y$, separated by $L_y$.
Orange and green spheres mark the in-plane positions of the Se and Ge atoms of the GeSe sublayer next to graphene.}
\label{fig:bands}
\end{figure*}

\section{Spin texture and spin relaxation}
\label{sec:fields}

\subsection{Bands and local spin-orbit fields}

Figure~\ref{fig:bands} shows the bands of graphene near the $K$ valley and the two dominant local spin-orbit fields for the independently relaxed structures $\Pmin$ and $\Mmax$.
Both fields belong to couplings that are even under $\sigma^{xz}$ and therefore do not change upon polarization reversal at fixed registry.
Consequently, we can attribute the differences in their strengths between $\Pmin$ and $\Mmax$ to the interlayer registry.

Panels (a) and (d) compare the first-principles bands along $k_x$ with those of the downfolded Hamiltonian in the supercell representation of Sec.~\ref{sec:model}.
After the small rigid shifts specified in the caption, the downfolded Hamiltonian reproduces the first-principles bands within $0.1$~meV over the range shown.
The Supplemental Material~\cite{SM} shows the same agreement along $k_y$ and compares the spin splittings farther from the Dirac point.

Panels (b), (c), (e), and (f) show $\lambda^y_{\rm VZ}(\mathbf{r})$ and $\lambda_{R1}(\mathbf{r})$.
The spatial resolution distinguishes weak local couplings from sizable local contributions of opposite signs that partially cancel upon averaging.
Both fields vary predominantly along the zigzag direction $x$.
The dominant Fourier component generally has $G_x=5(2\pi/L_x)$ along $x$, which corresponds to the period $L_x/5=a_0a/(a-a_0)$ of the local alignment between the graphene zigzag chains and the GeSe lattice.
Along the armchair direction $y$, where the two lattices share the same periodicity $L_y$, the spatial variation is considerably weaker.

The in-plane valley-Zeeman field $\lambda^y_{\rm VZ}(\mathbf{r})$ is positive almost everywhere in $\Pmin$ and throughout the supercell in $\Mmax$ [panels (b) and (e)], so local contributions predominantly reinforce each other in both structures.
In contrast, $\lambda_{R1}(\mathbf{r})$ is predominantly positive in $\Pmin$ but changes sign over a substantial fraction of the supercell in $\Mmax$ [panels (c) and (f)], and the partial cancellation reduces its average.
The field $\lambda_{R2}(\mathbf{r})$, shown in the Supplemental Material~\cite{SM}, also varies predominantly along $x$ and changes sign across the supercell in both structures, consistent with the small magnitude of the effective coupling $\lambda_{R2}$.

\begin{figure*}[t]
\centering
\includegraphics[width=\textwidth]{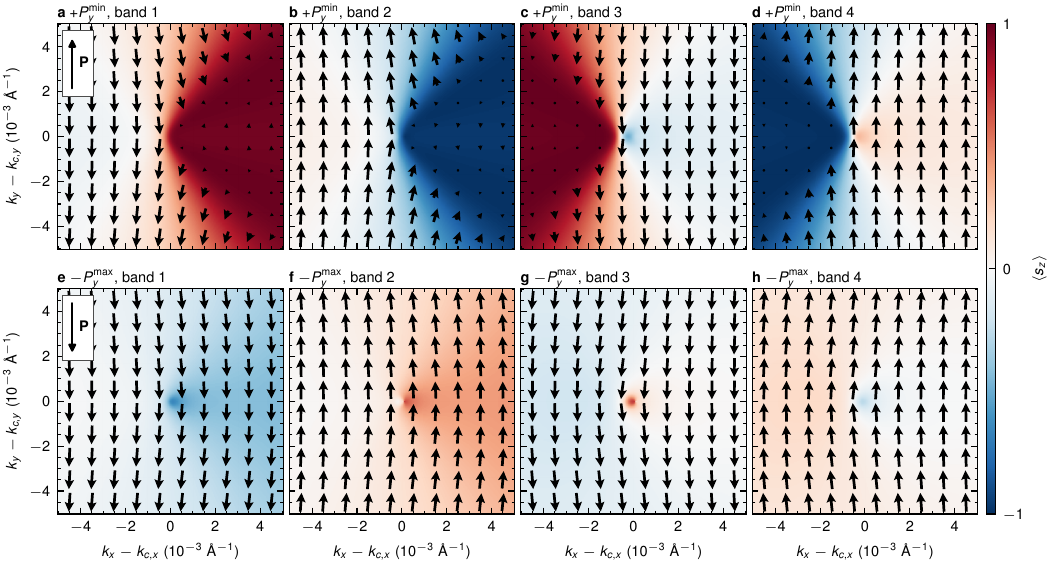}
\caption{Spin texture of the four Dirac bands in valley $K$ for (a)--(d) $\Pmin$ and (e)--(h) $\Mmax$, from the $\mathbf{k}\cdot\mathbf{p}$ expansion of the downfolded Hamiltonian about $\mathbf{k}_c$.
The band number increases with energy.
Color indicates $\langle s_z\rangle$, and arrows show the in-plane spin components $(\langle s_x\rangle,\langle s_y\rangle)$.
The boxed arrows indicate the direction of $\mathbf{P}$.}
\label{fig:texture}
\end{figure*}
\subsection{Spin texture}

Figure~\ref{fig:texture} shows the spin expectation values of the four Dirac bands from the $\mathbf{k}\cdot\mathbf{p}$ expansion of the downfolded Hamiltonian about the cone center $\mathbf{k}_c$.
For $\Mmax$, the spins remain nearly parallel or antiparallel to the $y$ axis, with $\langle s_y\rangle\approx\pm1$ along the Fermi contours, which indicates a nearly persistent spin texture.
In $\Pmin$, the spin direction varies appreciably along the contours.
At the Dirac point, the spins of the two valence bands of $\Pmin$ point predominantly along $z$.

To understand the microscopic origin of the different spin textures, we derive the effective spin-orbit field that acts on the electrons of graphene.
Sufficiently far from the Dirac point, the energy separation between the conduction and valence bands considerably exceeds the characteristic spin-orbit energy scale, and we can neglect the spin-orbit-induced mixing between them.
To first order in the spin-orbit interaction, we therefore project $H_{\rm SOC}$ onto the orbital eigenstates of $H_{\rm orb}$, $H_{\rm SOC}^{n\tau}(\mathbf{q})= \langle\psi_{n\tau}(\mathbf{q})| H_{\rm SOC} |\psi_{n\tau}(\mathbf{q})\rangle$, where $|\psi_{n\tau}(\mathbf{q})\rangle$ denotes the eigenstate of the conduction ($n=+1$) or valence ($n=-1$) band in valley $\tau$.

For a chemical potential $\mu$ with $|\mu-E_D|\gg|\Delta|$, the electronic states at the Fermi level have approximately equal weights on the two graphene sublattices, which suppresses the contributions of the sublattice-dependent couplings $\lambda_{\rm KM}$ and $\lambda_z^y$.
We parametrize the Fermi contour as $\mathbf{q}=k_F(\cos\varphi,\sin\varphi)$, where $k_F$ is the Fermi wave vector and $\varphi$ is the polar angle measured from the positive $k_x$ direction.
The sublattice expectation values in the state $\psi_{n\tau}$ are then $\langle\sigma_x\rangle_{n\tau}\approx n\tau\cos\varphi$, $\langle\sigma_y\rangle_{n\tau}\approx n\sin\varphi$, and $\langle\sigma_z\rangle_{n\tau}\approx0$.
The projected spin-orbit Hamiltonian takes the form $H_{\rm SOC}^{n\tau}=(\hbar/2) \boldsymbol{\omega}\cdot\mathbf{s}$, with the spin precession vector $\boldsymbol{\omega}$ given by
\begin{equation}
\frac{\hbar}{2}\boldsymbol{\omega}=
\tau\boldsymbol{\Lambda}
+n\left(-R_x\sin\varphi,\,
R_y\cos\varphi,\,R_z\cos\varphi\right),
\label{eq:Omega}
\end{equation}
where $\boldsymbol{\Lambda}=(0,\lambda^y_{\rm VZ},\lambda_{\rm VZ})$ is the valley-Zeeman field and $\mathbf{R}=(R_x,R_y,R_z)=(\lambda_{R2},\lambda_{R1},\lambda^z_x)$ contains the amplitudes of the generalized Rashba field.
Equation~(\ref{eq:Omega}) neglects additional momentum-dependent corrections of order $k_F$ and contributions proportional to $\langle\sigma_z\rangle\simeq\Delta/(\mu-E_D)$.
The out-of-plane Rashba component $nR_z\cos\varphi$ has the same angular dependence as the ferroelectric Rashba term $(\hat{\mathbf{y}}\times\mathbf{q})\cdot\mathbf{s} =-q_xs_z$ of GeSe~\cite{MGK+24}, where $\hat{\mathbf{y}}$ is the unit vector along $y$.

The competition between the two dominant interactions is most evident in the $y$ component of the effective field, $\tau\lambda^y_{\rm VZ}+n\lambda_{R1}\cos\varphi$.
In $\Mmax$, $\lambda^y_{\rm VZ}>|\lambda_{R1}|$, so the $y$ component retains its sign around the entire contour within each valley.
In $\Pmin$, $\lambda_{R1}>\lambda^y_{\rm VZ}$, and the two contributions cancel at particular angles.
Near the cancellation, the remaining field components can rotate the spin away from $y$ toward $z$.

In contrast to graphene on hexagonal transition-metal dichalcogenides, where the valley-Zeeman field is perpendicular to the graphene plane~\cite{Gmitra2016,GIK+17}, the dominant valley-Zeeman field in graphene/GeSe lies along the in-plane polarization axis.
Its existence does not require a finite ferroelectric polarization: the operator $\tau s_y$ is invariant under both $\sigma^{yz}$ and $\sigma^{xz}$, so a nonpolar $C_{2v}$ structure also allows it.

\begin{figure}[t]
\centering
\includegraphics[width=\columnwidth]{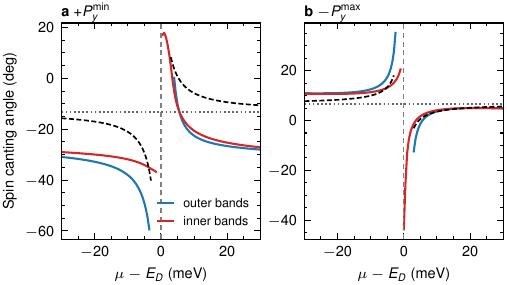}
\caption{Canting angle of the spins out of the graphene plane, $\arctan(\langle s_z\rangle/\langle s_y\rangle)$, in valley $K$ for (a) $\Pmin$ and (b) $\Mmax$ as a function of $\mu-E_D$.
Solid lines show the spin averaged over the Fermi contour of the outer (blue) and inner (red) bands of the two spin-split pairs, from the $\mathbf{k}\cdot\mathbf{p}$ expansion of Fig.~\ref{fig:texture}.
Dashed lines show the angle of the valley-Zeeman field, Eq.~(\ref{eq:Lambda_mu}), and dotted lines its limit $\theta_s$ far from the Dirac point.}
\label{fig:canting}
\end{figure}

The finite out-of-plane coupling $\lambda_{\rm VZ}$ cants the valley-Zeeman field out of the graphene plane by the angle $\theta_s=\arctan(\lambda_{\rm VZ}/\lambda^y_{\rm VZ})$.
Using the parameters of Table~\ref{tab:hamiltonian}, we obtain $\theta_s\approx-13^\circ$ for $\Pmin$ and $+7^\circ$ for $\Mmax$.
Closer to the Dirac point, the sublattice-dependent couplings $\lambda_{\rm KM}$ and $\lambda_z^y$ also contribute to the valley-Zeeman field and modify the canting angle.
To first order in $\Delta/(\mu-E_D)$, the field becomes
\begin{equation}
\boldsymbol{\Lambda}(\mu)=\Big(0,\;\lambda^y_{\rm VZ}+\frac{\lambda^y_z\Delta}{\mu-E_D},\;\lambda_{\rm VZ}+\frac{\lambda_{\rm KM}\Delta}{\mu-E_D}\Big).
\label{eq:Lambda_mu}
\end{equation}
Figure~\ref{fig:canting} compares the canting angle of $\boldsymbol{\Lambda}(\mu)$ with that of the spins themselves, $\arctan(\langle s_z\rangle/\langle s_y\rangle)$, averaged over the Fermi contour of each band.
Between $5$ and $20$~meV from $E_D$, the spins of $\Mmax$ follow the valley-Zeeman field and cant by $-1^\circ$ to $17^\circ$.
Their average has a length of at least $0.98$, so the spin texture is persistent, but its axis rotates with doping.
In $\Pmin$, the Rashba field exceeds the valley-Zeeman field and the spins cant further than $\boldsymbol{\Lambda}$, by $-10^\circ$ to $-49^\circ$, with an average of length $0.77$ to $0.88$.

\subsection{Spin relaxation}

Within the Dyakonov-Perel spin relaxation mechanism~\cite{DP72}, electron spins precess about a momentum-dependent effective spin-orbit field.
The two contributions to the field in Eq.~(\ref{eq:Omega}) have distinct momentum dependences.
The valley-Zeeman field is independent of momentum within each valley but reverses its direction between the $K$ and $K'$ valleys, whereas the Rashba field varies continuously along the Fermi contour.
Consequently, the two contributions have different correlation times~\cite{Cummings2017,MGK+24}: the intervalley scattering time $\tau_{iv}$ characterizes the randomization of the valley-Zeeman field, and the momentum relaxation time $\tau_p$ that of the Rashba field.

In the Dyakonov-Perel regime, the spin precession angle accumulated during the correlation time of each field is small, and we obtain the spin relaxation rates from the relaxation-rate tensor that we derive in the Supplemental Material~\cite{SM}.
In the limit $|\boldsymbol{\Lambda}|^2\tau_{iv} \gg|\mathbf{R}|^2\tau_p$, the axis of the longest-lived spins approximately aligns with the valley-Zeeman field $\boldsymbol{\Lambda}$.
The ratio of the spin lifetime $\tau^s_\parallel$ along $\boldsymbol{\Lambda}$ to the lifetime $\tau^s_x$ along the $x$ axis gives the spin lifetime anisotropy
\begin{equation}
\frac{\tau^s_\parallel}{\tau^s_x}
\approx
\frac{2|\boldsymbol{\Lambda}|^2}
{R_x^2+R_\perp^2}
\frac{\tau_{iv}}{\tau_p},
\label{eq:aniso}
\end{equation}
where $R_\perp=R_z\cos\theta_s-R_y\sin\theta_s$ is the signed amplitude of the Rashba field component perpendicular to $\boldsymbol{\Lambda}$ within the $yz$ plane.
Using the parameters of Table~\ref{tab:hamiltonian} and assuming $\tau_{iv}/\tau_p=10$~\cite{MGK+24}, we obtain spin lifetime anisotropies of approximately 50 for $\Pmin$, at the minimum of the sliding energy, and 600 for $\Mmax$, at the maximum.

At fixed registry, reversing the ferroelectric polarization changes the signs of both $R_z$ and $\theta_s$, while preserving $R_x$ and $R_y$.
Consequently, $R_\perp$ reverses sign, whereas $R_\perp^2$ and $|\boldsymbol{\Lambda}|^2$ remain unchanged.
Ferroelectric switching therefore reverses the canting of the long-lived spin axis while preserving the spin lifetime anisotropy.

In contrast to graphene on hexagonal transition-metal dichalcogenides, where out-of-plane spins live longest~\cite{Cummings2017,GIK+17}, the long-lived spin axis in graphene/GeSe lies nearly parallel to the in-plane polarization, similar to graphene/SnTe~\cite{MGK+24}.
Spin-precession measurements sensitive to the orientation of the injected spins could test the predicted spin lifetime anisotropy~\cite{SST+25}.

Our estimates require both $2|\boldsymbol{\Lambda}|\tau_{iv}/\hbar\ll1$ and $2|\mathbf{R}|\tau_p/\hbar\ll1$.
For the spin-orbit couplings obtained in our work, the former condition requires $\tau_{iv}\ll0.3$~ps, corresponding to $\tau_p\ll30$~fs for $\tau_{iv}/\tau_p=10$.
The clean-limit transport calculations of Sec.~\ref{sec:responses} describe a complementary regime in which the disorder-induced broadening is smaller than the characteristic spin-orbit splittings.

\section{Charge-to-spin conversion and nonlinear Hall response}
\label{sec:responses}

We now examine the out-of-plane Edelstein response and the nonlinear Hall effect, both of which require broken threefold symmetry, and compare them with the spin Hall conductivity.
\begin{figure*}[t]
\centering
\includegraphics[width=\textwidth]{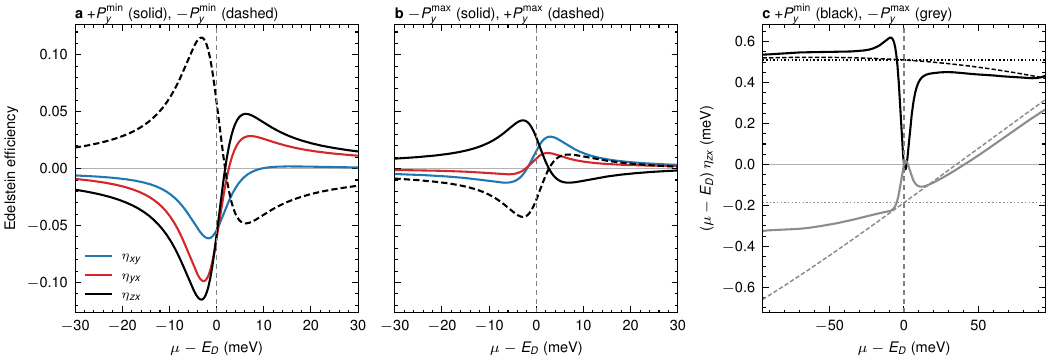}
\caption{Charge-to-spin conversion efficiency in graphene/GeSe at $T=30$~K as a function of $\mu-E_D$.
Solid lines in (a) and (b) show $\eta_{xy}$ (blue), $\eta_{yx}$ (red), and $\eta_{zx}$ (black) for $\Pmin$ and $\Mmax$, respectively.
Dashed black lines show $\eta_{zx}$ for the corresponding polarization-reversed structures (a) $\Mmin$ and (b) $\Pmax$.
The in-plane components coincide for each pair of mirror images.
(c) Product $(\mu-E_D)\eta_{zx}$ over a wider energy range for $\Pmin$ (black) and $\Mmax$ (gray).
Solid lines show the results of the downfolded Hamiltonian, dashed lines the predictions of Eq.~(\ref{eq:angular}), and dotted lines those without the spin-dependent tilts, $\boldsymbol{\beta}=0$.}
\label{fig:REE}
\end{figure*}
\subsection{Current-induced spin density}
\label{sec:ree}

A charge current in graphene/GeSe can generate a nonequilibrium spin density both within and perpendicular to the graphene plane.
To quantify the Edelstein response, we define the dimensionless charge-to-spin conversion tensor $\eta$ through
\begin{equation}
\delta s_i=\frac{1}{ev}\sum_{j=x,y}\eta_{ij}j_j,
\label{eq:efficiency}
\end{equation}
where $\delta s_i$ is the density of the spin component $i=x,y,z$ in units of $\hbar/2$, $j_j$ is the two-dimensional charge current density along $j$, $e>0$ is the elementary charge, and $v=(v_x+v_y)/2$ is the mean Dirac velocity.
Within the constant relaxation-time approximation, the spin density and the charge current are both proportional to $\tau_p$, so $\eta$ does not depend on it.
With our normalization, an ideal helical Dirac cone has a transverse conversion efficiency of unit magnitude.

The mirror $\sigma^{yz}$ constrains the response for either orientation of $\mathbf{P}$.
Under reflection, the charge current transforms as a polar vector and the spin density as an axial vector.
Thus $j_x$, $\delta s_y$, and $\delta s_z$ change sign, whereas $j_y$ and $\delta s_x$ remain unchanged.
A current along the polarization axis can therefore induce only $\delta s_x$, through $\eta_{xy}$, whereas a current perpendicular to it can induce only $\delta s_y$ and $\delta s_z$, through $\eta_{yx}$ and $\eta_{zx}$.
Threefold rotational symmetry would further require $\eta_{xy}=-\eta_{yx}$~\cite{OMR+17}.
In graphene/GeSe, the two in-plane coefficients are independent, and on the hole-doped side they even have the same sign in both structures [Figs.~\ref{fig:REE}(a) and~\ref{fig:REE}(b)].

The largest peak in the conversion efficiency occurs for $\eta_{zx}$, although the dominant valley-Zeeman field lies nearly in the graphene plane.
At $30$~K and carrier densities of order $10^9$~cm$^{-2}$, the peak magnitude of $\eta_{zx}$ reaches about $10\%$ of the ideal helical value in $\Pmin$ and less than $5\%$ in $\Mmax$.
All three components peak in magnitude and change sign within about $10$~meV of $E_D$.
The sign changes reflect the opposite spin textures of electron- and hole-like states~\cite{DBD14,OMR+17}.
Farther from $E_D$, the magnitudes generally decrease as $1/|\mu-E_D|$, except for $\eta_{zx}$ in $\Mmax$ on the electron side.
At fixed registry, polarization reversal switches the sign of $\eta_{zx}$ while preserving $\eta_{xy}$ and $\eta_{yx}$, exactly as the reflection $\sigma^{xz}$ requires.

The relative magnitudes of the in-plane efficiencies also depend on the interlayer registry.
While $|\eta_{yx}|$ generally exceeds $|\eta_{xy}|$ in $\Pmin$, we observe the opposite trend in $\Mmax$, although $|\lambda_{R1}|>|\lambda_{R2}|$ in both structures.
The reversed order reflects the fact that charge-to-spin conversion depends on the variation of the spin orientation along the Fermi contour.
For a perfectly uniform spin texture, a current-induced redistribution of electronic occupations leaves the total spin unchanged.

To identify which part of the spin texture generates $\delta s_z$, we use the effective field of Eq.~(\ref{eq:Omega}) in semiclassical Boltzmann theory~\cite{SM}.
For $|\mu-E_D|$ large compared with the spin splittings and $|\Delta|$, the leading term in an expansion in the Rashba interaction is
\begin{equation}
\eta_{zx}\approx\frac{\cos\theta_s\,R_\perp}{\mu-E_D}.
\label{eq:etazx}
\end{equation}
Since $\boldsymbol{\Lambda}$ lies close to the $y$ axis, the transverse Rashba component $R_\perp$ points nearly along $z$ and rotates the spins out of the plane as the momentum varies along the Fermi contour.
The out-of-plane response can therefore dominate even when $|\lambda_x^z|$ is much smaller than $|\lambda_{R1}|$.
Even for $R_z=0$, the in-plane Rashba amplitude $R_y$ generates an out-of-plane spin accumulation through $R_\perp=-R_y\sin\theta_s$ if the valley-Zeeman field has both in-plane and out-of-plane components.
Since $\eta_{zx}$ is linear in $R_\perp$, whereas the relaxation rate of the long-lived spins depends on $R_\perp^2$ [Eq.~(\ref{eq:aniso})], polarization reversal can switch the out-of-plane spin accumulation while preserving the spin lifetime anisotropy.

For $\Pmin$, $|\mathbf{R}|>|\boldsymbol{\Lambda}|$, so the first-order expansion is insufficient for a quantitative comparison.
Without expanding in $\mathbf{R}$, we obtain~\cite{SM}
\begin{align}
(\mu-E_D)\,\eta_{zx}
\simeq\frac{1}{\pi}\int_0^{2\pi}&d\varphi\,
\Big[b_z\cos\varphi+
\hat b_z\sin\varphi\,\frac{\partial b}{\partial\varphi}
\nonumber\\
&+q_0\Big(\frac{\partial b_z}{\partial q}-\hat b_z\frac{\partial b}{\partial q}\Big)\cos\varphi\Big].
\label{eq:angular}
\end{align}
The vector $\mathbf{b}(q,\varphi)=\boldsymbol{\Lambda}+(-R_x\sin\varphi,R_y\cos\varphi,R_z\cos\varphi)+q\cos\varphi\,\boldsymbol{\beta}$ is the effective field on the conduction band in valley $K$, which includes the spin-dependent tilts $\boldsymbol{\beta}=(0,\beta_y,\beta_z)$ of Eq.~(\ref{eq:tilt}).
Its magnitude is $b=|\mathbf{b}|$, its normalized $z$ component is $\hat b_z=b_z/b$, and we evaluate the integrand at $q=q_0=(\mu-E_D)/(\hbar v)$, the Fermi wave vector without spin-orbit coupling.
For $\boldsymbol{\beta}=0$, the field does not depend on $q$ and the last term vanishes.
The integral retains the projection onto separate conduction and valence bands and thus holds only sufficiently far from $E_D$.

To factor out the leading energy dependence, Fig.~\ref{fig:REE}(c) shows $(\mu-E_D)\eta_{zx}$.
Without the tilts, the projected model predicts the same value of the product for electrons and holes at equal $|\mu-E_D|$.
For $|\mu-E_D|$ between 10 and 30~meV, we average the numerical values of the product at equal $|\mu-E_D|$ over the electron and hole sides.
The averages agree with Eq.~(\ref{eq:angular}) at $\boldsymbol{\beta}=0$ within 2\% for $\Pmin$ and have 10\% to 17\% smaller magnitudes for $\Mmax$.
The unaveraged results, however, reveal a larger $|\eta_{zx}|$ on the hole-doped side.

We trace the electron-hole asymmetry to different terms in the two structures by comparing the downfolded Hamiltonian with the four-band model of Eqs.~(\ref{eq:Horb}), (\ref{eq:Hsoc}), and (\ref{eq:tilt}) with the parameters of Table~\ref{tab:hamiltonian}.
For $\Pmin$, the asymmetry within about 20~meV of $E_D$ arises predominantly from the sublattice-dependent terms proportional to $\sigma_z$, which Eq.~(\ref{eq:angular}) omits; farther from $E_D$, the terms linear in momentum take over.
For $\Mmax$, the spin-dependent tilts dominate the asymmetry and reverse the sign of $\eta_{zx}$ again at $\mu-E_D\approx40$~meV [Fig.~\ref{fig:REE}(c)], where their contribution cancels that of the Rashba field~\cite{SM}.

\begin{figure*}[t]
\centering
\includegraphics[width=\textwidth]{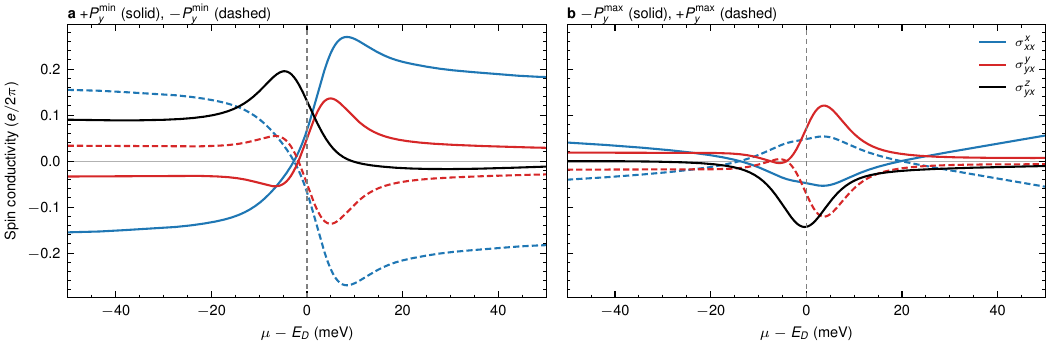}
\caption{Intrinsic spin conductivity of graphene/GeSe for an electric field along $x$ as a function of the chemical potential relative to the Dirac-point energy $E_D$ at $T=30$~K.
Panels (a) and (b) show the longitudinal spin conductivity $\sigma^x_{xx}$ (blue), the unconventional spin Hall conductivity $\sigma^y_{yx}$ (red), and the conventional spin Hall conductivity $\sigma^z_{yx}$ (black) for $\Pmin$ and $\Mmax$ (solid lines), respectively.
Dashed lines correspond to the polarization-reversed structures $\Mmin$ and $\Pmax$, respectively.
The conventional spin Hall conductivity coincides for each pair of mirror images.}
\label{fig:shcx}
\end{figure*}

To estimate the magnitude of the experimentally accessible spin accumulation, we consider a representative two-dimensional charge current density of $j_x=10$~A/m.
For $|\eta_{zx}|=0.03$, the value about 20~meV below $E_D$ in $\Pmin$ at a hole density of about $5\times10^{10}$~cm$^{-2}$, and $v\approx8\times10^5$~m/s, Eq.~(\ref{eq:efficiency}) yields an out-of-plane spin density of approximately $2\times10^8$~cm$^{-2}$ in units of $\hbar/2$.
The peak value $|\eta_{zx}|\approx0.1$ does not apply at such a current density: near $E_D$, the few $10^9$ carriers per cm$^2$ present at 30~K carry at most about 5~A/m, even if all of them move at $v$.
A perpendicularly magnetized ferromagnetic contact could detect the spin accumulation locally, as could a measurement of the spin-orbit torque on an adjacent magnetic layer with perpendicular magnetic anisotropy~\cite{Rassekh2026,Brizolla2026}.
Local detection is particularly relevant because the out-of-plane spins are nearly perpendicular to the valley-Zeeman field and can precess as they propagate away from the current-carrying region.

Ferroelectric switching also offers a possible way to separate the in-plane and out-of-plane spin components.
A ferromagnetic detector with its magnetization tilted within the $yz$ plane would be sensitive to both.
For a fixed charge current along $x$ and a fixed detector magnetization, reversing the polarization at fixed registry preserves the contribution from $\delta s_y$ while reversing that from $\delta s_z$.
Consequently, the sum and difference of the signals for opposite polarization orientations could isolate the in-plane and out-of-plane contributions, respectively, provided that the detector responds linearly and its sensitivity remains unchanged upon switching.

\subsection{Spin Hall effect and longitudinal spin currents}\label{sec:she}

The spin conductivity tensor $\sigma^\gamma_{ab}$ relates the spin current density $J_a^\gamma$ to the applied electric field $E_b$ through
\begin{equation}
J_a^\gamma=\sum_b\sigma^\gamma_{ab}E_b,
\label{eq:shc}
\end{equation}
where $a$ denotes the direction of spin current propagation, $b$ the direction of the electric field, and $\gamma$ the spin polarization direction.
For in-plane fields and spin currents, the mirror $\sigma^{yz}$ allows six independent tensor components.
The components $\sigma^z_{xy}$ and $\sigma^z_{yx}$ describe the conventional spin Hall effect, in which the spin polarization is perpendicular to both the electric field and the direction of spin current propagation.
In contrast, $\sigma^y_{xy}$ and $\sigma^y_{yx}$ describe unconventional transverse spin currents with an in-plane spin polarization.
The reduced symmetry also permits longitudinal spin currents with spin polarization along the $x$ axis, described by $\sigma^x_{xx}$ and $\sigma^x_{yy}$.

Figure~\ref{fig:shcx} shows the intrinsic spin conductivity for an electric field along $x$ at $T=30$~K for the four graphene/GeSe structures.
The components for a field along $y$, shown in the Supplemental Material~\cite{SM}, have comparable magnitudes, although no crystal symmetry relates the two sets.
The components with in-plane spin polarization reach magnitudes comparable to those of the conventional spin Hall conductivity.
At fixed registry, polarization reversal preserves the conventional spin Hall conductivities, whereas all four components with in-plane spin polarization reverse sign.

The conventional spin Hall effect and the Edelstein effect both contribute to an out-of-plane spin signal for an electric field along $x$.
Since polarization reversal preserves $\sigma^z_{yx}$ but reverses $\eta_{zx}$, it provides a possible way to distinguish the two contributions.

\begin{figure*}[t]
\centering
\includegraphics[width=\textwidth]{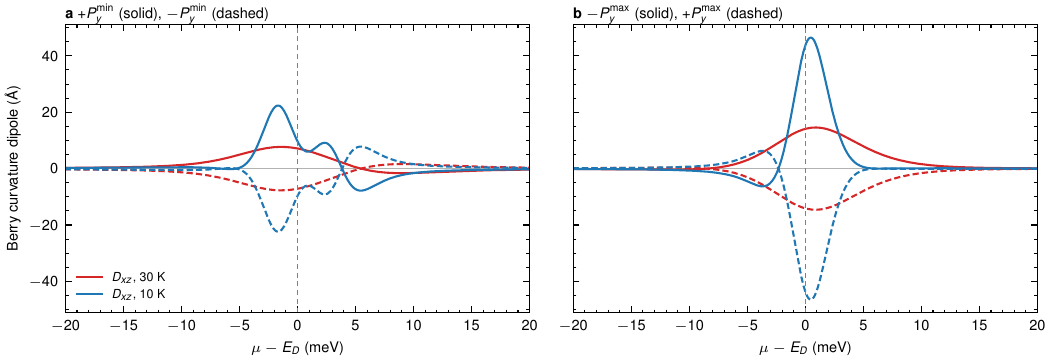}
\caption{Berry curvature dipole $D_{xz}$ as a function of the chemical potential relative to the Dirac-point energy $E_D$ at $T=30$~K (red) and $10$~K (blue).
Panels (a) and (b) show $\Pmin$ and $\Mmax$ (solid lines), respectively, together with their polarization-reversed counterparts $\Mmin$ and $\Pmax$ (dashed lines).}
\label{fig:BCD}
\end{figure*}

\subsection{Berry curvature dipole and nonlinear Hall effect}
\label{sec:bcd}

Although time-reversal symmetry forbids an intrinsic anomalous Hall conductivity, it permits a finite Berry curvature dipole, which gives rise to the nonlinear Hall effect~\cite{Sodemann2015,Ma2019,Kang2019}.
For a two-dimensional system, the Berry curvature dipole is
\begin{equation}
D_{az}=\sum_m\int\frac{d^2k}{(2\pi)^2}\,
f_0\big(\varepsilon_m(\mathbf{k})\big)
\,\partial_{k_a}\Omega^m_z(\mathbf{k}),
\label{eq:BCD}
\end{equation}
where $a=x,y$, $\varepsilon_m(\mathbf{k})$ and $\Omega^m_z(\mathbf{k})$ are the energy and the out-of-plane Berry curvature of band $m$, respectively, and $f_0(\varepsilon)= \{\exp[(\varepsilon-\mu)/k_BT]+1\}^{-1}$ is the equilibrium Fermi-Dirac distribution at temperature $T$, with the Boltzmann constant $k_B$.
Under the mirror $\sigma^{yz}$, both $k_x$ and $\Omega_z^m$ change sign, whereas $k_y$ remains unchanged, so only $D_{xz}$ can be finite.

For an arbitrary in-plane electric field $\mathbf{E}=(E_x,E_y)$, the nonlinear Hall current takes the form~\cite{Sodemann2015}
\begin{equation}
j_x\propto D_{xz}E_xE_y,\qquad
j_y\propto-D_{xz}E_x^2.
\label{eq:NLH}
\end{equation}
An electric field perpendicular to the ferroelectric polarization therefore generates a nonlinear Hall current along the polarization axis, whereas an electric field parallel to the polarization generates none.

Figure~\ref{fig:BCD} shows $D_{xz}$ for the four graphene/GeSe structures.
At fixed registry, polarization reversal reverses its sign and preserves its magnitude.
The dipole is appreciable only within a few meV of the Dirac point, where the gaps between the two middle bands, 1.6~meV in $\Pmin$ and below 0.1~meV in $\Mmax$, concentrate the Berry curvature.
At $T=10$~K, its magnitude reaches several tens of \AA{}, while thermal broadening at $30$~K reduces the maximum by approximately a factor of three.
At $\mu-E_D=-20$~meV, it has fallen to between $0.1$ and $0.3$~\AA\ and arises mostly from the tilt $t$ of Eq.~(\ref{eq:tilt}).
Integrating Eq.~(\ref{eq:BCD}) by parts expresses $D_{xz}$ through electronic states in the vicinity of the Fermi level; the results differ from those of Eq.~(\ref{eq:BCD}) by at most 3\% of the peak for $\Pmin$ and 20\% for $\Mmax$, where the two middle bands nearly touch.

The narrow energy range of the dipole suggests that its experimental observation requires careful tuning of the chemical potential near the Dirac point and a charge-density inhomogeneity below approximately $3\times10^9$~cm$^{-2}$, the density at which the Fermi energy reaches 5~meV.
To estimate the signal, we consider an electric field of amplitude $E_x$ and low frequency $\omega$, which drives a Hall current density of amplitude $|j_y^{2\omega}|=e^3\tau_p|D_{xz}|E_x^2/(2\hbar^2)$ at frequency $2\omega$~\cite{Sodemann2015}.
In an open circuit, a Hall field $|E_y^{2\omega}|=|j_y^{2\omega}|/\sigma_{yy}$ balances it, where $\sigma_{yy}$ is the linear charge conductivity along $y$.
Both $|j_y^{2\omega}|$ and $\sigma_{yy}$ are proportional to $\tau_p$, so the Hall field does not depend on it.
With the calculated $\sigma_{yy}$ and $|D_{xz}|\approx7$~\AA\ at 30~K and $\mu-E_D=-3$~meV, a field $E_x=10^3$~V/m gives $|E_y^{2\omega}|/E_x\approx3\times10^{-4}$ in both registries, a second-harmonic voltage of about $0.3~\mu$V per micrometer of sample width.

A single in-plane electric field perpendicular to $\mathbf{P}$ can drive the out-of-plane spin accumulation and the nonlinear Hall current simultaneously.
At 30~K, both responses are large just below the Dirac point: at $\mu-E_D=-3$~meV, where $|\eta_{zx}|$ peaks in both registries, $|\eta_{zx}|=0.12$ and $|D_{xz}|=7.0$~\AA\ in $\Pmin$, and $|\eta_{zx}|=0.04$ and $|D_{xz}|=7.4$~\AA\ in $\Mmax$.
On the electron side, $\eta_{zx}$ vanishes already $2$ to $3$~meV above $E_D$, and at the higher hole doping of the estimate in Sec.~\ref{sec:ree}, only the spin accumulation remains sizable.

\subsection{Interplay between ferroelectric polarization
and interlayer registry}
\label{sec:registry}

While the mirror $\sigma^{xz}$ fixes how each response changes upon polarization reversal at fixed registry, changing the registry at fixed polarization leads to a qualitatively different behavior.
Near the Dirac point, both the Berry curvature dipole and the conventional spin Hall conductivity change sign between the two registries.
In contrast, $\eta_{zx}$ generally retains its sign, although its magnitude changes substantially; exceptions occur near its zero crossing and at larger electron doping in the registry of $\Mmax$.
We can understand the contrast by considering the sublattice-dependent couplings, which interlayer sliding reverses: the reversal approximately maps the effective Hamiltonian of one registry onto that of the other under the momentum reflection $k_y\rightarrow-k_y$, as we show in the Appendix.
At 30~K, the dipole has opposite signs in the two registries for $\mu-E_D$ between about $-8$ and $+5$~meV, and $\sigma^z_{xy}$ between about $-57$ and $+28$~meV.
The component $\sigma^z_{yx}$, which a field along $x$ drives, has opposite signs for $\mu-E_D$ below about $+9$~meV, although in the registry of $\Mmax$ its magnitude stays below $0.01$ in units of $e/2\pi$ for $\mu-E_D<-20$~meV.
Our findings suggest that the current-induced out-of-plane spin accumulation provides a more robust probe of the ferroelectric polarization than the nonlinear Hall response in the presence of variations in the interlayer registry.

\section{Conclusions}
\label{sec:conclusions}

We have demonstrated that switching the in-plane ferroelectric polarization of monolayer GeSe enables selective control of spin and charge transport in graphene.
An electric field perpendicular to the polarization simultaneously generates an out-of-plane spin accumulation and a nonlinear Hall current, both of which reverse upon ferroelectric switching.
At the same time, polarization reversal preserves the in-plane Edelstein response and the conventional spin Hall conductivity while reversing spin currents with in-plane spin polarization.

The interplay between the predominantly in-plane valley-Zeeman field and the anisotropic Rashba interaction governs both charge-to-spin conversion and spin relaxation.
The same transverse component of the Rashba field enters the out-of-plane Edelstein response linearly and the spin relaxation rate quadratically.
Consequently, ferroelectric switching reverses the out-of-plane spin accumulation and the canting of the long-lived spin axis while preserving the spin lifetime anisotropy.

Ferroelectric polarization reversal and interlayer sliding have distinct signatures in the transport properties of graphene.
Within a few meV of the Dirac point, changing the interlayer registry reverses the Berry curvature dipole and the conventional spin Hall conductivity between the two registries considered, whereas the out-of-plane Edelstein response generally retains its sign.
Complementary measurements of spin accumulation and Hall transport could therefore distinguish ferroelectric switching from interlayer sliding.
Our findings highlight the potential of in-plane ferroelectrics for the nonvolatile electrical control of spin and charge transport in graphene.

\begin{acknowledgments}
We performed the first-principles calculations at the Swiss National Supercomputing Centre (CSCS) under Project No.~lp186.
Y.Z.~used the AI coding assistant Claude Code (Anthropic; Claude Opus 5.5, Opus 5.6, and Fable 5.2 models) to help write and debug the calculation, analysis, and plotting scripts of our work and to revise the manuscript text, reviewed every change, and takes full responsibility for the content.
M.M. acknowledges the financial support by the EU NextGenerationEU through the Recovery and Resilience Plan for Slovakia under the Project No. 09I02-03-V01-00012, by the APVV grant APVV-23-0430, and VEGA grants 2/0081/26 and 2/0133/25.
\end{acknowledgments}

\section*{Data availability}
The data that support our findings will be openly available in the GitHub repository \url{https://github.com/yaroslav-zhumagulov/graphene_gese}.

\appendix*

\section{Effect of interlayer registry on the signs
of the transport coefficients}
\label{app:registry}

Near the Dirac point, the Berry curvature dipole has the same sign in the independently relaxed structures $\Pmin$ and $\Mmax$, even though it reverses upon polarization reversal at fixed registry.
To understand the apparent discrepancy, we separate the comparison into two steps,
\begin{equation}
\Pmin \xrightarrow{\ \sigma^{xz}\ } \Mmin
     \xrightarrow{\ \mathrm{sliding}\ } \Mmax ,
\label{eq:registry_steps}
\end{equation}
which do not assume a particular switching pathway.

The reflection $\sigma^{xz}$ relates $\Pmin$ and $\Mmin$ exactly, and the second column of Table~\ref{tab:responses} gives the parity of each response under it.
For example, $\eta_{zx}$ changes sign because the reflection reverses the induced spin density $\delta s_z$ while preserving the driving current $j_x$.

The second step, from $\Mmin$ to $\Mmax$, reverses the three couplings proportional to $\sigma_z$ as well as the cone shift $\Delta_x$ and the tilt $t$ (Sec.~\ref{sec:sym}).
In the linear Dirac model, the cone shift simply moves the origin of momentum in each valley, and the tilt matters only away from the Dirac point.
For the three terms proportional to $\sigma_z$, reversing their signs has the same effect as interchanging the sublattice labels $A$ and $B$.
The interchange, represented by $\sigma_x$, also reverses $\sigma_y$ while leaving $\sigma_x$ and all spin operators unchanged.
It therefore changes the sign of the kinetic term $\hbar v_y k_y\sigma_y$ in Eq.~(\ref{eq:Horb}), just as a reflection $k_y\to-k_y$ would.

If we neglect $\lambda_{R2}$ and hold the coupling magnitudes and velocities fixed, interchanging the sublattice labels in one Hamiltonian maps it onto the other at the reflected momentum.
The mapping is only approximate, because the coupling magnitudes and velocities of the two registries differ.
Moreover, the interchange reverses the Rashba term $-\lambda_{R2}\sigma_y s_x$, whereas $\lambda_{R2}$ retains its sign upon sliding.

The momentum reflection reverses the $y$ component of the velocity and the Berry curvature while preserving the $x$ component of the velocity and the spin components.
It therefore predicts that sliding reverses $D_{xz}$ and $\sigma^z_{xy}$ but preserves the sign of $\eta_{zx}$.
The third column of Table~\ref{tab:responses} gives the predictions for all seven coefficients, and multiplying the signs in the second and third columns gives the predicted sign change between $\Pmin$ and $\Mmax$.

\begin{table}[t]
\caption{\label{tab:responses}Parity of the responses,
$+$ kept and $-$ reversed, under the polarization reversal at fixed registry, $\sigma^{xz}$, and under the registry change $\Mmin\to\Mmax$, which in the four-band model acts as the reflection $k_y\to-k_y$ up to $\lambda_{R2}$.
Their product predicts the change between the relaxed structures $\Pmin$ and $\Mmax$; the last two columns give the computed change at the Dirac point and 20~meV below it, at 30~K.}
\begin{ruledtabular}
\begin{tabular}{lccccc}
Component & $\sigma^{xz}$ & $k_y\to-k_y$ & Product
& $E_D$ & $E_D-20$~meV \\
\hline
$\eta_{xy}$ & $+$ & $-$ & $-$ & $-$ & $+$ \\
$\eta_{yx}$ & $+$ & $+$ & $+$ & $-$ & $+$ \\
$\eta_{zx}$ & $-$ & $+$ & $-$ & $-$ & $-$ \\
$D_{xz}$ & $-$ & $-$ & $+$ & $+$ & $-$ \\
$\sigma^z_{xy}$ & $+$ & $-$ & $-$ & $-$ & $-$ \\
$\sigma^x_{xx}$ & $-$ & $+$ & $-$ & $-$ & $-$ \\
$\sigma^y_{xy}$ & $-$ & $-$ & $+$ & $+$ & $-$ \\
\end{tabular}
\end{ruledtabular}
\end{table}

At $\mu=E_D$, the product correctly predicts whether each coefficient changes sign in six of the seven cases.
The two sign reversals of $D_{xz}$ cancel, which explains why the dipole has the same sign in $\Pmin$ and $\Mmax$.
The exception is $\eta_{yx}$, which changes sign even though both parities are positive.
The four-band model accounts for the exception once we include the changes in coupling magnitudes.
With the parameters of Table~\ref{tab:hamiltonian}, it reproduces the calculated signs of all seven coefficients in both structures at $\mu=E_D$ and at $\mu-E_D=-20$~meV.

At $\mu-E_D=-20$~meV, the product of the parities fails for $\eta_{xy}$, $D_{xz}$, and $\sigma^y_{xy}$.
In the four-band model, $\lambda_{R2}$, the only coupling to $s_x$ in Eq.~(\ref{eq:Hsoc}), reverses the predicted signs of $\eta_{xy}$ and $\sigma^y_{xy}$.
The dipole deviates from the prediction because it arises mostly from the tilt $t$, which also changes sign with the registry.

\bibliography{biblio}

\end{document}


\makeatletter
\setlength{\@fptop}{0pt}\setlength{\@fpsep}{18pt}\setlength{\@fpbot}{0pt plus 1fil}
\makeatother

\title{Supplemental Material for ``Charge-to-spin conversion and nonlinear Hall transport in graphene controlled by in-plane polarization switching of ferroelectric GeSe''}

\author{Yaroslav Zhumagulov}
\affiliation{Institute of Physics, \'Ecole Polytechnique F\'ed\'erale de Lausanne (EPFL), CH-1015 Lausanne, Switzerland}
\author{Marko Milivojevi\'c}
\affiliation{Institute of Informatics, Slovak Academy of Sciences, 84507 Bratislava, Slovakia}
\affiliation{Faculty of Physics, University of Belgrade, 11001 Belgrade, Serbia}

\maketitle

All symbols keep their meaning from the main text; we define only the additional ones.

\section*{Local spin-orbit fields}

\begin{figure*}[!ht]
\centering
\includegraphics{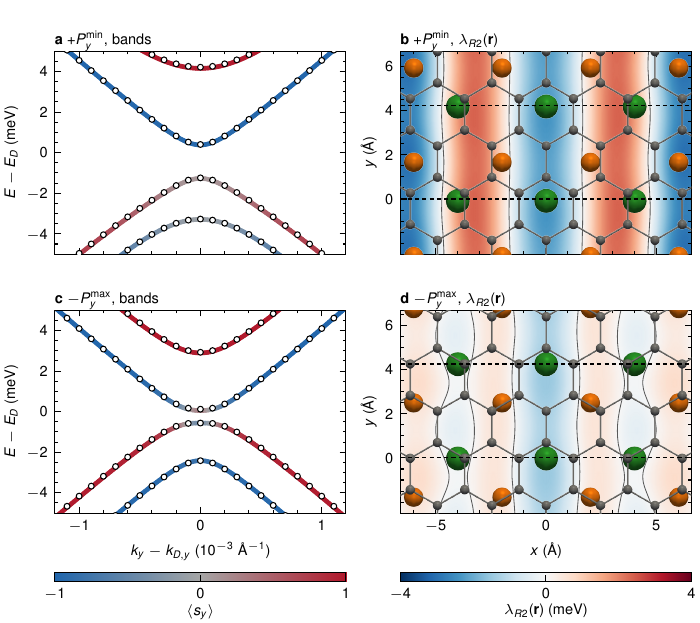}
\caption{\label{fig:ky}Bands along $k_y$ and the Rashba field $\lambda_{R2}(\mathbf{r})$ for (a), (b) $\Pmin$ and (c), (d) $\Mmax$, drawn as in Fig.~2 of the main text.
Circles in (a) and (c) denote the first-principles bands, and lines, colored by $\langle s_y\rangle$, the downfolded bands with the rigid shifts of Fig.~2 of the main text.}
\end{figure*}

Table~\ref{tab:averages} lists the supercell averages of the spin-orbit fields that enter Eq.~(3) of the main text, and Figs.~\ref{fig:ky}(b) and~\ref{fig:ky}(d) show the Rashba field $\lambda_{R2}(\mathbf{r})$.

\begin{table}[!ht]
\caption{\label{tab:averages}Supercell averages of the local spin-orbit fields for $\Pmin$ and $\Mmax$, in meV.}
\begin{ruledtabular}
\begin{tabular}{lcc}
Coupling & $\Pmin$ & $\Mmax$ \\
\hline
$\lambda_{\rm KM}$ & $-0.70$ & $+0.57$ \\
$\lambda_{\rm VZ}$ & $-0.22$ & $+0.11$ \\
$\lambda^z_x$ & $+0.39$ & $-0.10$ \\
$\lambda^y_{\rm VZ}$ & $+1.18$ & $+1.24$ \\
$\lambda^y_z$ & $-0.40$ & $-0.33$ \\
$\lambda_{R1}$ & $+1.32$ & $+0.38$ \\
$\lambda_{R2}$ & $-0.13$ & $-0.12$ \\
\end{tabular}
\end{ruledtabular}
\end{table}

\section*{Terms linear in momentum}

Besides the two velocities and the three tilts of Table~I of the main text, time reversal and the mirror $\sigma^{yz}$ allow the eleven linear terms of Table~\ref{tab:linear}.
The $\mathbf{k}\cdot\mathbf{p}$ expansion of Figs.~3 and 4 of the main text contains all sixteen linear terms; at $|\mathbf{q}|=4\times10^{-3}$~\AA$^{-1}$, it reproduces the energies of the downfolded Hamiltonian to within $0.06$~meV and its spin expectation values to within $0.01$.

\begin{table}[!ht]
\caption{\label{tab:linear}Terms linear in $\mathbf{q}$ other than the velocities and the tilts, in meV\,\AA, and their parity under $\sigma^{xz}$.}
\begin{ruledtabular}
\begin{tabular}{lccc}
Operator & $\sigma^{xz}$ & $\Pmin$ & $\Mmax$ \\
\hline
$\tau q_x\sigma_z$ & odd & $-9.1$ & $+2.9$ \\
$q_x\sigma_xs_y$ & even & $-10.6$ & $-13.8$ \\
$q_x\sigma_xs_z$ & odd & $-1.3$ & $-9.5$ \\
$q_x\sigma_zs_y$ & odd & $+3.2$ & $+2.7$ \\
$q_x\sigma_zs_z$ & even & $-1.5$ & $+1.1$ \\
$\tau q_x\sigma_ys_x$ & even & $+2.0$ & $+1.8$ \\
$q_ys_x$ & even & $-5.0$ & $-3.3$ \\
$q_y\sigma_xs_x$ & even & $-0.6$ & $-3.0$ \\
$q_y\sigma_zs_x$ & odd & $-1.2$ & $-1.0$ \\
$\tau q_y\sigma_ys_y$ & even & $-11.4$ & $-11.3$ \\
$\tau q_y\sigma_ys_z$ & odd & $-2.0$ & $-2.9$ \\
\end{tabular}
\end{ruledtabular}
\end{table}

\section*{Comparison with first principles}

\begin{figure*}[!ht]
\includegraphics[width=\textwidth]{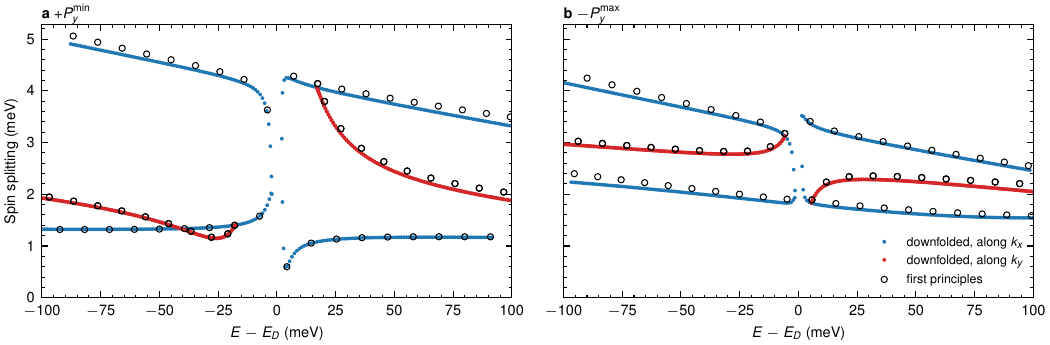}
\caption{\label{fig:splitting}Spin splitting of the Dirac bands against their mean energy measured from the Dirac point, for (a) $\Pmin$ and (b) $\Mmax$.
Dots show the downfolded bands along $k_x$ (blue) and $k_y$ (red) through $K$, and circles the first-principles bands.}
\end{figure*}

Figure~\ref{fig:ky} compares the downfolded bands with first principles along $k_y$, and Fig.~\ref{fig:splitting} compares the spin splittings of the Dirac bands farther from the Dirac point.
The splittings agree within $0.10$~meV up to $50$~meV from the Dirac point and within $0.18$~meV up to $100$~meV.

\section*{Spin relaxation tensor}

We derive the spin relaxation-rate tensor $\Gamma$ that underlies the spin lifetime anisotropy, Eq.~(7) of the main text.
We split the spin precession vector of Eq.~(5) of the main text into the contributions of the valley-Zeeman and Rashba fields, $\boldsymbol{\omega}=\boldsymbol{\omega}_{\rm VZ}+\boldsymbol{\omega}_{\rm R}$.
In the Dyakonov-Perel regime~\cite{DP72,Cummings2017}, the ensemble-averaged spin polarization $\mathbf{S}$ relaxes as $\dot{\mathbf{S}}=-\Gamma\mathbf{S}$, where the dot denotes the time derivative.
Assuming statistically independent fluctuations of the two fields, we obtain the tensor components
\begin{align}
\Gamma_{ij}
&=\tau_{iv}\left[
\langle\omega_{\rm VZ}^2\rangle\delta_{ij}
-\langle\omega_{{\rm VZ},i}
\omega_{{\rm VZ},j}\rangle\right]
\nonumber\\
&\quad+\tau_p\left[
\langle\omega_{\rm R}^2\rangle\delta_{ij}
-\langle\omega_{{\rm R},i}
\omega_{{\rm R},j}\rangle\right],
\label{eq:Gamma_general}
\end{align}
where $i,j=x,y,z$, $\delta_{ij}$ is the Kronecker delta, and the angular brackets denote the average over the two valleys and the Fermi contour.

Since $s_x$ is even under the mirror $\sigma^{yz}$, whereas $s_y$ and $s_z$ are odd, the relaxation of the $x$ component of spin decouples from that of the $y$ and $z$ components.
With $\langle\sin^2\varphi\rangle =\langle\cos^2\varphi\rangle=1/2$ and $\langle\sin\varphi\cos\varphi\rangle=0$ for the polar angle $\varphi$ on the Fermi contour, the nonzero components are
\begin{align}
\Gamma_{xx}
&=\frac{4\tau_{iv}}{\hbar^2}
(\Lambda_y^2+\Lambda_z^2)
+\frac{2\tau_p}{\hbar^2}(R_y^2+R_z^2),
\nonumber\\
\Gamma_{yy}
&=\frac{4\tau_{iv}}{\hbar^2}\Lambda_z^2
+\frac{2\tau_p}{\hbar^2}(R_x^2+R_z^2),
\nonumber\\
\Gamma_{zz}
&=\frac{4\tau_{iv}}{\hbar^2}\Lambda_y^2
+\frac{2\tau_p}{\hbar^2}(R_x^2+R_y^2),
\nonumber\\
\Gamma_{yz}=\Gamma_{zy}
&=-\frac{4\tau_{iv}}{\hbar^2}\Lambda_y\Lambda_z
-\frac{2\tau_p}{\hbar^2}R_yR_z ,
\label{eq:Gamma}
\end{align}
where $\Lambda_y=\lambda^y_{\rm VZ}$ and $\Lambda_z=\lambda_{\rm VZ}$ are the components of $\boldsymbol{\Lambda}$.

The spin lifetime along the $x$ axis is $\tau_x^s=1/\Gamma_{xx}$.
The smaller eigenvalue of the $yz$ block of the tensor determines the longest spin lifetime within the $yz$ plane.

In the limit of Eq.~(7) of the main text, the principal axis with the longest spin lifetime points approximately along the unit vector $\hat{\mathbf{e}}_\parallel=\boldsymbol{\Lambda}/|\boldsymbol{\Lambda}|=(0,\cos\theta_s,\sin\theta_s)$.
Projecting $\Gamma$ onto $\hat{\mathbf{e}}_\parallel$ gives, to leading order, the relaxation rate along it,
\begin{equation}
\frac{1}{\tau_\parallel^s}
\approx
\hat{\mathbf{e}}_\parallel\cdot
\Gamma\hat{\mathbf{e}}_\parallel
=\frac{2\tau_p}{\hbar^2}
\left(R_x^2+R_\perp^2\right).
\label{eq:tau_parallel}
\end{equation}
The valley-Zeeman field does not contribute, because spins parallel to $\boldsymbol{\Lambda}$ do not precess about it.
In the same limit, the relaxation rate of spins along the $x$ axis reduces to
\begin{equation}
\frac{1}{\tau_x^s}
\approx\frac{4\tau_{iv}}{\hbar^2}
|\boldsymbol{\Lambda}|^2 .
\label{eq:tau_x}
\end{equation}
The ratio of Eqs.~(\ref{eq:tau_x}) and~(\ref{eq:tau_parallel}) is Eq.~(7) of the main text.

To test the limit, we diagonalize the full tensor of Eq.~(\ref{eq:Gamma}) for $\tau_{iv}/\tau_p=10$ and obtain anisotropies of approximately 56 for $\Pmin$ and 612 for $\Mmax$, in good agreement with the estimates of the main text.

\section*{Out-of-plane Edelstein efficiency}

We derive Eqs.~(9) and (10) of the main text for the efficiency $\eta_{zx}$, that is, for an electric field $E_x$ along $x$.
We write $\tilde{\mu}=\mu-E_D$ and assume that $|\tilde{\mu}|$ is large compared with both the spin-orbit splittings and $|\Delta|$, so that the projection onto individual Dirac bands of Sec.~IV of the main text applies.

We first omit the spin-dependent tilts.
For the conduction band ($n=+1$), the projected Hamiltonian in valley $\tau$ is $H_{\rm eff}=\hbar vq\,s_0+\mathbf{b}(\varphi)\cdot\mathbf{s}$, where $\mathbf{q}=q(\cos\varphi,\sin\varphi)$ and $\mathbf{b}=\tau\boldsymbol{\Lambda}+\mathbf{R}_\varphi$ is the effective field of Eq.~(5) of the main text, with the Rashba part $\mathbf{R}_\varphi$.
We write $b$ for the magnitude of $\mathbf{b}$ and $\hat{\mathbf{b}}=\mathbf{b}/b$ for its direction.
The spin-orbit interaction splits the band into two branches, $\nu=\pm1$, with energies $\varepsilon_\nu=\hbar vq+\nu b$ and spin expectation values $\nu\hat{\mathbf{b}}$.
Their Fermi wave vectors are
\begin{equation}
q_\nu(\varphi)=
\frac{\tilde{\mu}-\nu b}{\hbar v}.
\label{eq:fermi_momenta}
\end{equation}
The angular dependence of the spin splitting also modifies the group velocity along $x$,
\begin{equation}
u_{\nu x}=\frac{1}{\hbar}
\frac{\partial\varepsilon_\nu}{\partial q_x}
=v\cos\varphi-
\frac{\nu\sin\varphi}{\hbar q}
\frac{\partial b}{\partial\varphi}.
\label{eq:group_velocity}
\end{equation}

Within the constant relaxation-time approximation at zero temperature, the field $E_x$ changes the distribution function by
\begin{equation}
\delta f_\nu=\kappa u_{\nu x}
\delta(\varepsilon_\nu-\tilde{\mu}),
\end{equation}
with $\kappa=-e\tau_p E_x$.
The resulting charge current density and spin density are
\begin{align}
j_x&=-e\sum_\nu\int\frac{d^2q}{(2\pi)^2}\,
u_{\nu x}\delta f_\nu,
\label{eq:current_boltzmann}\\
\delta s_z&=\sum_\nu\int\frac{d^2q}{(2\pi)^2}\,
\nu\hat{b}_z\,\delta f_\nu.
\label{eq:spin_boltzmann}
\end{align}
Time reversal relates states in opposite valleys with opposite velocities and spin expectation values, and $\delta f_\nu$ also changes sign between them.
The two valleys therefore contribute equally to both $j_x$ and $\delta s_z$, and we evaluate the ratio for a single valley.

To leading order in the ratio of the spin-orbit splitting to $\tilde{\mu}$, Eq.~(\ref{eq:current_boltzmann}) gives
\begin{equation}
j_x\simeq-\frac{e\kappa q_0v}{2\pi\hbar},
\label{eq:current_analytic}
\end{equation}
with $q_0=\tilde{\mu}/(\hbar v)$.
The radial integration in Eq.~(\ref{eq:spin_boltzmann}) gives
\begin{equation}
\delta s_z=\frac{\kappa}{(2\pi)^2\hbar v}
\int_0^{2\pi}d\varphi\,
\sum_\nu \nu q_\nu\hat{b}_z
u_{\nu x}(q_\nu,\varphi)
=\delta s_z^{(1)}+\delta s_z^{(2)},
\label{eq:spin_radial}
\end{equation}
where the two contributions come from the two terms of Eq.~(\ref{eq:group_velocity}).

The first contribution arises from the difference $q_+-q_-=-2b/(\hbar v)$ between the Fermi wave vectors of the two branches,
\begin{align}
\delta s_z^{(1)}
&=\frac{\kappa}{(2\pi)^2\hbar}
\int_0^{2\pi}d\varphi\,
(q_+-q_-)\hat{b}_z\cos\varphi
\nonumber\\
&=-\frac{\kappa}{2\pi^2\hbar^2v}
\int_0^{2\pi}d\varphi\,
b_z\cos\varphi
=-\frac{\kappa R_z}{2\pi\hbar^2v},
\label{eq:spin_first}
\end{align}
where the constant part $\tau\Lambda_z$ of $b_z=\tau\Lambda_z+R_z\cos\varphi$ vanishes upon integration.
The second contribution originates from the angular variation of the spin splitting,
\begin{equation}
\delta s_z^{(2)}
=-\frac{\kappa}{2\pi^2\hbar^2v}
\int_0^{2\pi}d\varphi\,
\hat{b}_z\sin\varphi
\frac{\partial b}{\partial\varphi}.
\label{eq:spin_second}
\end{equation}
Inserting Eqs.~(\ref{eq:current_analytic}), (\ref{eq:spin_first}), and (\ref{eq:spin_second}) into $\eta_{zx}=ev\,\delta s_z/j_x$ gives Eq.~(10) of the main text for $\boldsymbol{\beta}=0$.
The result applies to arbitrary relative strengths of the Rashba and valley-Zeeman interactions, provided that $b$ remains finite along the Fermi contour.

For the valence band ($n=-1$), the spin-independent dispersion changes sign and $-\mathbf{R}_\varphi$ replaces $\mathbf{R}_\varphi$.
Since $\mathbf{R}_{\varphi+\pi}=-\mathbf{R}_\varphi$, a shift of the integration variable by $\pi$ gives the same product $\tilde{\mu}\,\eta_{zx}$ for electron and hole doping at equal $|\tilde{\mu}|$.
The integral therefore applies to both bands with the field $\mathbf{b}$ of the conduction band.

To obtain Eq.~(9) of the main text, we consider the limit of weak Rashba coupling, $|\mathbf{R}|\ll|\boldsymbol{\Lambda}|$.
Expanding the magnitude of the effective field to first order in $\mathbf{R}$ gives
\begin{equation}
b\simeq|\boldsymbol{\Lambda}|+
\tau\frac{\boldsymbol{\Lambda}\cdot\mathbf{R}}
{|\boldsymbol{\Lambda}|}\cos\varphi.
\end{equation}
Since the derivative $\partial b/\partial\varphi$ is already of first order in $\mathbf{R}$, we retain only the zeroth-order direction, $\hat{b}_z\simeq\tau\Lambda_z/|\boldsymbol{\Lambda}|$.
Equation~(\ref{eq:spin_second}) then yields
\begin{equation}
\delta s_z^{(2)}
\simeq\frac{\kappa}{2\pi\hbar^2v}
\frac{\Lambda_z
(\boldsymbol{\Lambda}\cdot\mathbf{R})}
{|\boldsymbol{\Lambda}|^2},
\label{eq:spin_second_result}
\end{equation}
and the sum of the two contributions is
\begin{align}
\delta s_z
&\simeq-\frac{\kappa}{2\pi\hbar^2v}
\left[
R_z-
\frac{\Lambda_z
(\boldsymbol{\Lambda}\cdot\mathbf{R})}
{|\boldsymbol{\Lambda}|^2}
\right]
\nonumber\\
&=-\frac{\kappa}{2\pi\hbar^2v}
\frac{\Lambda_y(\Lambda_yR_z-\Lambda_zR_y)}
{|\boldsymbol{\Lambda}|^2}.
\label{eq:spin_total}
\end{align}
The first line shows that the angular correction to the group velocity cancels the contribution of the Rashba field parallel to the valley-Zeeman field.
Only the transverse component within the $yz$ plane remains: with $\boldsymbol{\Lambda}=|\boldsymbol{\Lambda}|(0,\cos\theta_s,\sin\theta_s)$, the last fraction equals $\cos\theta_s\,R_\perp$, and dividing by Eq.~(\ref{eq:current_analytic}) gives Eq.~(9) of the main text for both electron and hole doping.

Finally, we include the spin-dependent tilts $\boldsymbol{\beta}$.
The spin splitting then depends on $q$, which adds the term $\nu\cos\varphi\,(\partial b/\partial q)/\hbar$ to the group velocity in Eq.~(\ref{eq:group_velocity}) and makes $\hat{\mathbf{b}}$ differ between the two Fermi wave vectors.
The first change cancels against the density of states in the radial integration.
The second replaces $(q_+-q_-)\hat b_z$ in Eq.~(\ref{eq:spin_first}) by $(q_+-q_-)\,\partial(q\hat b_z)/\partial q$ to leading order in $b/\tilde{\mu}$ and thereby gives the last term of Eq.~(10) of the main text.
The Rashba field changes sign between the conduction and valence bands and the tilt field does not, so the shift $\varphi\to\varphi+\pi$ now reverses the tilt field in the valence band.
The negative $q_0$ at $\tilde{\mu}<0$ accounts for the reversal, so Eq.~(10) of the main text applies to both bands.

Expanding to first order in $\mathbf{R}$ and $q_0\boldsymbol{\beta}$, we obtain
\begin{equation}
\eta_{zx}\simeq\cos\theta_s\left[\frac{R_\perp}{\mu-E_D}+\frac{2\beta_\perp}{\hbar v}\right],
\label{eq:eta_tilt}
\end{equation}
where $\beta_\perp=\beta_z\cos\theta_s-\beta_y\sin\theta_s$ equals $-5.2$~meV\,\AA\ for $\Pmin$ and $+13.9$~meV\,\AA\ for $\Mmax$.
In both structures, $\beta_\perp$ and $R_\perp$ have opposite signs, so the tilts increase $|\eta_{zx}|$ for holes and reduce it for electrons.
In $\Mmax$, where $|R_\perp|$ is small, the two terms cancel at $\mu-E_D=-\hbar vR_\perp/(2\beta_\perp)\approx35$~meV, close to the calculated sign change.

\section*{Spin conductivity for an electric field along $y$}

\begin{figure*}[!ht]
\centering
\includegraphics[width=\textwidth]{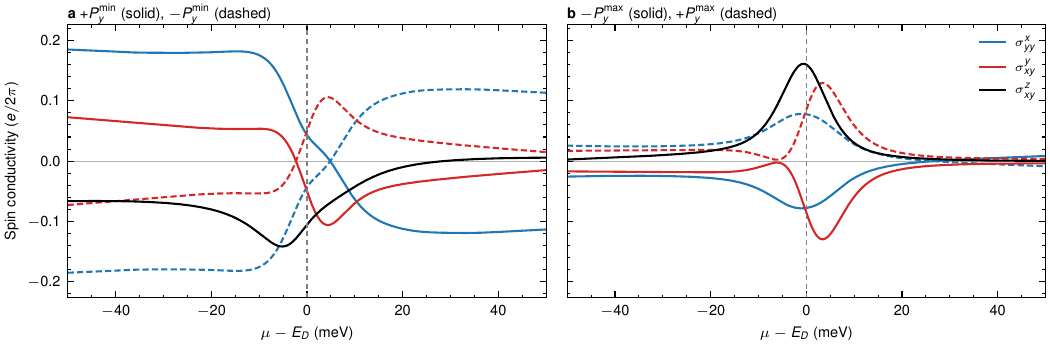}
\caption{\label{fig:shc}Intrinsic spin conductivity for an electric field along $y$ at $T=30$~K: the longitudinal component $\sigma^x_{yy}$ (blue), the unconventional spin Hall component $\sigma^y_{xy}$ (red), and the conventional spin Hall component $\sigma^z_{xy}$ (black), for (a) $\Pmin$ (solid) and $\Mmin$ (dashed) and (b) $\Mmax$ (solid) and $\Pmax$ (dashed).}
\end{figure*}

Figure~\ref{fig:shc} shows the components of the intrinsic spin conductivity for an electric field along the polarization axis $y$, which complement Fig.~6 of the main text.

\bibliography{biblio}

